\documentclass[aps,prd,reprint,twocolumn,10pt,superscriptaddress,longbibliography,floatfix,showkeys]{revtex4-2}

\usepackage{amsmath,amssymb,amsfonts}
\usepackage{graphicx}
\usepackage{booktabs}
\usepackage[bookmarks=true,colorlinks=true,linkcolor=blue,unicode=true]{hyperref}

\newcommand{\RR}{\mathbb{R}}
\newcommand{\ZZ}{\mathbb{Z}}

\newcommand{\aoref}{\texorpdfstring{\mbox{AO-MC$_{100}$\,+\,HGAM}}{AO-MC100 + HGAM}}

\newcounter{algorithm}
\makeatletter
\newenvironment{fixedalgorithm}{\par\addvspace{12pt}\noindent\begin{minipage}{\linewidth}}{\end{minipage}\par\addvspace{12pt}}
\makeatother

\begin{document}

\title{Treeon-Network Optimization for Static Multiquark Systems: Benchmarks and Cooperative Rearrangement}

\author{Ji-Chong Yang}
\email{yangjichong@lnnu.edu.cn}
\author{Tian-Yu Liu}
\email{15840016009@163.com}
\author{Bing-Dong Wan}
\email{wanbd@lnnu.edu.cn}
\thanks{Corresponding author}

\affiliation{Department of Physics, Liaoning Normal University, Dalian 116029, China}
\affiliation{Center for Theoretical and Experimental High Energy Physics, Liaoning Normal University, Dalian 116029, China}

\date{November 25, 2026}

\begin{abstract}
We minimize the total segment length of treeon networks, in which three directed unit-flux segments meet at each treeon or anti-treeon, with fixed positions of the external quarks and anti-quarks and movable treeons and anti-treeons. At fixed treeon and anti-treeon coordinates the color-resolved connection problem separates into three linear assignments. Moving the treeons and anti-treeons is a nonsmooth search over coordinates and connection graphs together. Our method uses a short entropy-regularized soft-matching stage, Soft--Hard Log-Sinkhorn (SHLS), to initialize geometric relaxation and then applies Hard Geometric Alternating Minimization (HGAM), which alternates exact reassignment with geometric-median updates. On 100 instances with fixed treeon and anti-treeon counts, ten independent starts give a mean relative excess of $0.197\%$ over a reference length from 100 Adam starts each refined by HGAM, against $0.248\%$ for pure HGAM from the same initial coordinates. Taking the shortest of the ten starts, SHLS+HGAM is shorter in 11 instances and pure HGAM in 9. The two agree to within $10^{-10}$ of the reference length in the remaining 80. For a static baryon and two symmetrically placed mesons, we identify a range of separations in the single-treeon sector where exchanging a quark with either meson alone raises the string energy. Exchanging with both mesons lowers the string energy. The meson strings provide the energy gain at one source geometry and the baryonic Y string at another.
\end{abstract}


\maketitle

\raggedbottom

\section{Introduction}\label{sec:introduction}

The long-distance interaction between static quarks is often described by a string contribution to the energy~\cite{Wilson1974,Bali2001}. Lattice calculations support a Y-shaped flux distribution for three quarks~\cite{Takahashi2001,Takahashi2002,Bissey2007}. With additional quarks and anti-quarks, disconnected meson strings, baryonic junctions, and larger connected networks can compete. In geometric flip--flop models, the potential follows the shortest of the available flux arrangements~\cite{Alexandrou2005,Alexandrou2002,Okiharu2005}.

The treeon construction idealizes this geometry using directed unit-flux segments that meet at three-way junctions~\cite{Wilczek2024,RossiVeneziano1977}. A treeon has three incoming segments, and an anti-treeon has three outgoing segments. We hold the external quarks and anti-quarks at fixed positions and optimize the number, positions, and connections of the internal treeons and anti-treeons. Unlike a fixed-topology Steiner problem, the present problem requires the connection graph to be determined together with the treeon and anti-treeon coordinates~\cite{GilbertPollak1968,HwangWinter1992}.

For fixed coordinates, the optimal connections follow from independent minimum-cost assignments in the three color channels. Moving the treeons and anti-treeons is more difficult. The minimum over assignments is generally nonsmooth, and local searches can converge to different connection graphs. We use a short entropy-regularized soft-matching stage, Soft--Hard Log-Sinkhorn (SHLS), to initialize the search. The geometric relaxation that follows, Hard Geometric Alternating Minimization (HGAM), alternates exact reassignment with geometric-median updates. We formulate the treeon problem as coupled assignment and optimization of the treeon and anti-treeon positions, and evaluate soft-matching initialization followed by geometric relaxation. Hungarian assignment, entropy regularization, and geometric-median updates are established ingredients. To isolate the effect of soft-matching initialization, we compare SHLS+HGAM with pure HGAM from identical initial coordinates and report both accuracy and runtime. Our comparison asks whether soft-matching initialization reduces the final network lengths enough to justify its additional computational cost.

Can two mesons together favor a rearrangement of the baryonic flux even when exchange with either meson alone costs energy? We compare both single-side exchanges with the configuration in which the two mesons each exchange a quark with the baryon. Section~\ref{sec:seven_source} evaluates their string energies at the same seven static sources.

We restrict the calculation to total segment length. The fixed color labels specify admissible connections and are not gauge-invariant observables. Coulomb terms, intrinsic energies of the treeons and anti-treeons, string fluctuations, and mixing among color couplings are omitted. The optimized graphs specify candidate paths for gauge-invariant operators. The color contractions at the external quarks and anti-quarks and the role of the gauge transport along those paths are discussed in Section~\ref{sec:conclusions}.

Section~\ref{sec:problem} defines the optimization problem. Section~\ref{sec:methods} gives the numerical methods, and Section~\ref{sec:validation} presents the benchmarks and analytic checks. Section~\ref{sec:seven_source} presents the seven-source result, and Section~\ref{sec:applications} studies three further prescribed geometries. Section~\ref{sec:conclusions} discusses the interpretation and limitations of the results.

\section{Treeon network optimization problem}\label{sec:problem}

\subsection{Fixed external quarks and anti-quarks and color balance}

Each of the $n$ external quarks and anti-quarks has a fixed position $\mathbf q_a$ and a color label $c_a$, where the subscript $a$ labels the quark or anti-quark, and,

\begin{align}
 Q&=\{(\mathbf q_a,c_a)\}_{a=1}^{n},\qquad \mathbf q_a\in\RR^3,
 \label{eq:external_input}\\
 c_a&\in\{R,G,B,\bar R,\bar G,\bar B\}.
 \label{eq:external_colors}
\end{align}

Here $R,G,B$ are the three color labels, and a bar denotes the opposite orientation. Thus $\bar R$ labels an anti-red anti-quark. The color labels specify which directed connections are admissible. A treeon has three incoming segments and an anti-treeon has three outgoing segments. If $M$ and $N$ are the numbers of external quarks and anti-quarks, respectively, an admissible network with $N_t$ treeons and $N_{\bar t}$ anti-treeons satisfies

\begin{equation}
3(N_t-N_{\bar t})=M-N.
\label{eq:triality_balance}
\end{equation}

This balance between the treeon and anti-treeon numbers implies the triality condition $M-N\in3\ZZ$. Each treeon contributes $+3$ and each anti-treeon contributes $-3$ to the external quark--anti-quark imbalance. The model minimizes the total geometric length $L(\mathcal G)$ of an admissible network $\mathcal G$. The index $e$ runs over the directed segments of $\mathcal G$. The symbol $|e|$ denotes the Euclidean length of segment $e$.

\begin{equation}
L(\mathcal G)=\sum_{e\in\mathcal G}|e|.
\label{eq:length_model}
\end{equation}

For string tension $\sigma$, the string contribution to the energy is $\sigma L(\mathcal G)$. The intrinsic energies of the treeons and anti-treeons can affect the preferred network~\cite{Komargodski2024}. They and other contributions to the static energy are omitted from the objective.

\subsection{Color-resolved network}\label{subsec:network}

For each color $c\in\{R,G,B\}$, let $Q_c$ and $Q_{\bar c}$ denote the corresponding external quark and anti-quark sets. At fixed treeon and anti-treeon positions, a segment carrying color $c$ starts at either an external quark of color $c$ or an anti-treeon and ends at either an external anti-quark of color $\bar c$ or a treeon. The two lists of possible starts $\mathcal U_c$ and ends $\mathcal V_c$ are therefore

\begin{align}
\mathcal U_c &=Q_c\sqcup\{\bar t_1,\ldots,\bar t_{N_{\bar t}}\},
\label{eq:source_pool}\\
\mathcal V_c &=Q_{\bar c}\sqcup\{t_1,\ldots,t_{N_t}\}.
\label{eq:pools}
\end{align}

where $t_1,\ldots,t_{N_t}$ are the treeons and $\bar t_1,\ldots,\bar t_{N_{\bar t}}$ are the anti-treeons. The disjoint unions in Eqs.~\eqref{eq:source_pool} and~\eqref{eq:pools} retain the labels of all nodes. A fixed ordering of each list defines the assignment-matrix indices. External quarks and anti-quarks, treeons, and anti-treeons remain distinct entries even when their coordinates coincide. Each anti-treeon appears once in every start list, and each treeon appears once in every end list. A perfect matching means a one-to-one pairing in which every item in both lists is used exactly once. Because each internal treeon or anti-treeon appears in all three color channels, it has three incident segments. A one-to-one matching in all three colors requires

\begin{equation}
N_c+N_{\bar t}=N_{\bar c}+N_t,
\qquad c=R,G,B,
\label{eq:color_balance}
\end{equation}

or, equivalently,

\begin{equation}
N_R-N_{\bar R}=N_G-N_{\bar G}=N_B-N_{\bar B}=N_t-N_{\bar t}.
\label{eq:delta}
\end{equation}

Here $N_c=|Q_c|$ and $N_{\bar c}=|Q_{\bar c}|$. The common length of the two lists for color $c$ is

\begin{equation}
n_c=N_c+N_{\bar t}=N_{\bar c}+N_t.
\label{eq:channel_dimension}
\end{equation}

The per-color balances imply Eq.~\eqref{eq:triality_balance}, but triality alone is insufficient for fixed color labels. For example, one red quark and one anti-green anti-quark satisfy $M-N=0$ but fail Eq.~\eqref{eq:color_balance} for every count pair.

For given numbers $N_t$ and $N_{\bar t}$ of treeons and anti-treeons, collect their coordinates in

\begin{equation}
\mathbf X=(\bar{\mathbf t}_1,\ldots,\bar{\mathbf t}_{N_{\bar t}},\mathbf t_1,\ldots,\mathbf t_{N_t})\in\RR^{3(N_t+N_{\bar t})}.
\label{eq:junction_coordinates}
\end{equation}

where $\bar{\mathbf t}_i\in\RR^3$ is the position of the anti-treeon $\bar t_i$ and $\mathbf t_i\in\RR^3$ is the position of the treeon $t_i$. Let $D^{(c)}(\mathbf X)$ be the matrix of straight-line distances between every item in $\mathcal U_c$ and every item in $\mathcal V_c$. The exact length at these positions is

\begin{equation}
 L_{\mathrm{exact}}(\mathbf X)=
 \sum_{c\in\{R,G,B\}}
 \min_{\pi_c}\sum_{i}D^{(c)}_{i,\pi_c(i)}(\mathbf X),
 \label{eq:hard_objective}
\end{equation}

where $\pi_c$ is a permutation of $\{1,\ldots,n_c\}$ for color channel $c$. An empty color channel contributes zero. Each permutation represents a one-to-one pairing, so every term is a linear assignment problem with Euclidean distance as its cost. We solve it exactly with the Hungarian algorithm \cite{Kuhn1955,Munkres1957}. The three minimizing pairings specify a directed, color-labeled multigraph. Parallel edges, disconnected components, and zero-length segments are permitted. Geometric crossings of drawn segments do not create additional vertices. Connectivity is a property of this graph.

The complete numerical problem is therefore

\begin{equation}
L_*(Q,\mathcal C)=\min_{(N_t,N_{\bar t})\in\mathcal C(Q)}\min_{\mathbf X} L_{\mathrm{exact}}^{(N_t,N_{\bar t})}(\mathbf X),
\label{eq:treeon_problem}
\end{equation}

where $\mathcal C(Q)$ is the finite set of count pairs tested in a calculation. We call each pair $(N_t,N_{\bar t})$ a `count sector'. For example, sector $(1,0)$ contains one treeon and no anti-treeon. The tested set is a declared numerical search domain. Two insertions of a coincident treeon--anti-treeon pair leave the total length unchanged. On a segment of one color, the segment is split into two parts and the treeon and the anti-treeon are joined by zero-length segments of the other two colors. At an arbitrary point, they are joined by zero-length segments of all three colors. Configurations whose treeon and anti-treeon counts differ by exactly one pair can therefore have equal or nearly equal $L$, and a numerical tolerance is used to treat them as the same. To define an order-independent preference among the candidates, define

\begin{align}
L_{\min}^{\rm found}&=\min_\alpha L_\alpha,
\label{eq:minimum_returned_length}\\
\mathcal A_{\rm tie}&=\{\alpha:L_\alpha-L_{\min}^{\rm found}<\tau_{\rm tie}\},
\quad \tau_{\rm tie}=10^{-3}.
\label{eq:tie_candidate_set}
\end{align}

Here a candidate is a tested count sector together with the configuration of treeons and anti-treeons that has the smallest exact length among those evaluated in that sector. The index $\alpha$ labels the candidates, and $L_\alpha$ is that smallest exact length. The quantity $L_{\min}^{\rm found}$ is the smallest $L_\alpha$, and $\tau_{\rm tie}$ is a fixed absolute tolerance in the same length units as $L$. The set $\mathcal A_{\rm tie}$ collects the candidates whose length is within $\tau_{\rm tie}$ of $L_{\min}^{\rm found}$. Within this set, prefer the smallest total number of treeons and anti-treeons, then the shortest length. If the selected configuration differs from the shortest candidate, its length exceeds $L_{\min}^{\rm found}$ by at most $\tau_{\rm tie}$. The rule thus selects the simplest graph within this tolerance, ranking candidates by the number of treeons and anti-treeons alone.

Count sectors are nested in length, because coincident treeons and anti-treeons are permitted. Any feasible network in sector $(N_t,N_{\bar t})$ is also feasible in sector $(N_t+1,N_{\bar t}+1)$ with the same length. Writing $L^\star_{N_t,N_{\bar t}}$ for the global minimum within one sector gives

\begin{equation}
 L^\star_{N_t+1,N_{\bar t}+1}\leq L^\star_{N_t,N_{\bar t}}.
 \label{eq:sector_nesting}
\end{equation}

A larger count sector can describe the same geometry through additional coincident treeon--anti-treeon pairs. We therefore distinguish the count sector $(N_t,N_{\bar t})$ in which a configuration is found from its `reduced sector', the count pair obtained after coincident pairs are deleted. The algorithm finds one final configuration. This configuration is selected from the count-sector search, after any accepted pair deletions and corresponding HGAM reruns. For this final configuration, the algorithm also reports the exact length and matchings, the count sector in which it was found, and its reduced sector. If only one count sector is declared, the search ends at the selected configuration without reduction.

\subsection{Truncation of the count-sector search}\label{subsec:sector_truncation}

Let $\delta=N_c-N_{\bar c}=N_t-N_{\bar t}$ denote the common color imbalance in Eq.~\eqref{eq:delta}. The minimally balanced sector has $N_t^{(0)}=\max(\delta,0)$ treeons and $N_{\bar t}^{(0)}=\max(-\delta,0)$ anti-treeons. According to Eq.~\eqref{eq:channel_dimension}, its number of segments in color channel $c$ is $S_c^{(0)}=\max(N_c,N_{\bar c})$. The total segment count in this sector is

\begin{equation*}
 S^{(0)}=\sum_{c\in\{R,G,B\}}\max(N_c,N_{\bar c})\equiv N_{t,\max}.
\end{equation*}

Adding a treeon--anti-treeon pair creates three additional segments. If the pair merely subdivides an existing segment, the triangle inequality precludes a length reduction. A pair can lower the total length through a rearrangement of the connections. For example, two long, nearly parallel red and green meson strings with nearby external quarks and nearby external anti-quarks can be replaced by four short segments attached to these external quarks and anti-quarks and a shared blue segment between a treeon and an anti-treeon.

The minimally balanced network contains $N_{t,\max}$ segments available for such rearrangements. This gives a natural estimate of the number of treeons needed in a reduced network of minimum length, $N_t\lesssim N_{t,\max}$. Additional pairs can also reorganize segments introduced by earlier pairs, and several pairs can contribute to a collective rearrangement. Moreover, the total treeon count includes any treeons required for the initial color balance. Establishing a rigorous bound would require controlling these effects.

We therefore impose the numerical cutoff $N_t\le\kappa N_{t,\max}$ in the benchmark search, where $\kappa$ is a tunable parameter. Increasing $\kappa$ explores a wider range of count sectors at greater computational cost. Each calculation declares its tested set.

\section{Numerical method}\label{sec:methods}

We first solve the assignment problem at fixed treeon and anti-treeon coordinates, then update those coordinates, and finally compare the results across independent starts and the declared count sectors. A `trajectory' is one run from an initial configuration, and a `restart' is an independent trajectory. ``Monte Carlo'' refers only to the random initialization. The objective and update rule are deterministic once the initial coordinates are fixed. Throughout this section, `exact' means that the best one-to-one matching is found for the stated treeon and anti-treeon coordinates. This definition does not establish a global minimum over all coordinates.

The algorithms constrain all internal coordinates to a box. If that box contains all external quarks and anti-quarks, this constraint does not increase the mathematical minimum of the length objective. Clamping every treeon and anti-treeon into that box leaves the external quarks and anti-quarks fixed and cannot increase any segment length, since clamping to a box is nonexpansive. The feasible mathematical minimum is therefore independent of the box whenever the box contains all external quarks and anti-quarks.

\subsection{Overview of the search}\label{subsec:method_overview}

This section describes two searches for the problem in Section~\ref{sec:problem}. The primary search is SHLS+HGAM and the reference search is \aoref{}. Both end with HGAM and differ in the stage before it, SHLS for the primary and alternating optimization with Monte Carlo initialization (AO-MC) for the reference. The subscript 100 gives the number of random starting configurations of AO-MC. HGAM, SHLS, and AO-MC are therefore three separate algorithms, of which only HGAM is shared. Starting from fixed external quarks and anti-quarks and tested count sectors, each search yields a matching graph, its length, and its count and reduced sectors.

HGAM is the shared refinement. At fixed positions the connections are three independent Hungarian assignments, and at fixed matchings each node's best position is the geometric median of its three neighbors. Alternating these steps never increases the length, so HGAM lowers the exact objective monotonically without a smoothing parameter.

SHLS is the stage before HGAM in the primary search. Because the exact length is nonsmooth when the optimal assignment changes, SHLS replaces the assignment temporarily by an entropy-regularized soft matching, smooth in the coordinates, and updates the coordinates by gradient steps while the regularization decreases. Exact checks retain the shortest configuration found for HGAM. SHLS permits updates before a matching is fixed and gives a reproducible start.

AO-MC is the stage before HGAM in the reference search. Each iteration solves the exact assignment by the Hungarian algorithm and takes one gradient step on the exact length (finite-difference slope, decreasing step size). A trajectory stops at an update limit or when successive lengths agree. It ends with HGAM, and the sector reference is the shortest refined length over the 100 starts. AO-MC is a reference because it targets the exact objective directly and is insensitive to a single start.

\subsection{\texorpdfstring{Exact assignment at fixed treeon and anti-treeon positions}{Exact assignment at fixed treeon and anti-treeon positions}}

For one color channel, let $D^{(c)}=(D^{(c)}_{ij})\in\RR^{n_c\times n_c}$ be its distance matrix, in the notation of Section~\ref{subsec:network}. The exact matching problem is to choose a permutation $\pi_c$ of $\{1,\ldots,n_c\}$ for which $\sum_i D^{(c)}_{i,\pi_c(i)}$ is minimal. We use the Hungarian algorithm \cite{Kuhn1955,Munkres1957,Schrijver2003}, which solves this finite pairing problem exactly. For fixed treeon and anti-treeon positions, each matrix entry is the length of one admissible segment. Selecting one entry in each row and column specifies the connections in that channel. This step changes the edges, while the treeon and anti-treeon coordinates remain fixed. Repeating this step for all three colors evaluates Eq.~\eqref{eq:hard_objective}. The full Hungarian routine is given in Appendix~\ref{app:implementation}, Algorithm~\ref{alg:hungarian}.

\subsection{Soft matching and coordinate derivatives}\label{subsec:fractional_matching}

SHLS is the initialization stage of the search. A soft matching distributes unit weight among several partners. SHLS temporarily replaces each one-to-one pairing by such a soft matching. We use the soft matching during the smooth search and report only the final exact matchings. Let $\mathcal B_{n_c}$ be the set of nonnegative $n_c\times n_c$ matrices whose rows and columns each sum to one. For the regularized distance matrix $\widehat{D}^{(c)}(\mathbf X)$ and entropy regularization parameter $\varepsilon>0$, let

\begin{equation}
 \begin{split}
 P^{(\varepsilon)}=\underset{P\in\mathcal B_{n_c}}{\operatorname{argmin}}
 \biggl[&\sum_{ij}P_{ij}\widehat{D}^{(c)}_{ij}\\
 &+\varepsilon\sum_{ij}P_{ij}(\log P_{ij}-1)\biggr].
 \end{split}
 \label{eq:soft_assignment}
\end{equation}

The entries $P_{ij}\in[0,1]$ are matching weights. The entry $P_{ij}$ is the share of row $i$ assigned to column $j$, and the constraints in $\mathcal B_{n_c}$ make the shares of every row and every column add to one. Because $\mathcal B_{n_c}$ is the convex hull of the permutation matrices, Eq.~\eqref{eq:soft_assignment} considers all matchings at once. The linear term $\sum_{ij}P_{ij}\widehat{D}^{(c)}_{ij}$ is the matching length averaged with the weights $P_{ij}$, so the weights tilt toward the shortest matching without committing to a single pairing. The entropy term makes the objective strictly convex and differentiable in the coordinates, which the updates below require. It also favors more diffuse matchings as $\varepsilon$ increases \cite{Sinkhorn1964,Cuturi2013,PeyreCuturi2019}. As $\varepsilon\to0$, $P^{(\varepsilon)}$ approaches a permutation matrix, that is, a single one-to-one matching, which is the exact optimum whenever that optimum is unique.

The row index $i$ labels the items of $\mathcal U_c$ (color-$c$ quarks and anti-treeons), and the column index $j$ labels the items of $\mathcal V_c$ (anti-quarks and treeons). Let $\mathbf u_i\in\RR^3$ be the coordinate of the $i$-th item of $\mathcal U_c$, and let $\mathbf v_j\in\RR^3$ be the coordinate of the $j$-th item of $\mathcal V_c$. We then evaluate the regularized distance

\begin{equation}
 \widehat{D}^{(c)}_{ij}=\sqrt{\lVert\mathbf u_i-\mathbf v_j\rVert^2+\rho_d},
 \label{eq:regularized_distance}
\end{equation}

with a small fixed $\rho_d>0$. The distance regularization $\rho_d$ keeps $\widehat{D}^{(c)}_{ij}$ and its derivative finite at coincident points. The Euclidean norm is not differentiable at $\mathbf u_i=\mathbf v_j$, and the coordinate derivatives in Eqs.~\eqref{eq:soft_row_gradient} and~\eqref{eq:soft_column_gradient} divide by $\widehat{D}^{(c)}_{ij}$. Coincident positions are not excluded, because a treeon or anti-treeon can coincide with another treeon, anti-treeon, external quark, or external anti-quark. The distance regularizer $\rho_d$ bounds the denominator below by $\sqrt{\rho_d}$, and for separations much larger than $\sqrt{\rho_d}$ it changes the distance by only $\mathcal O(\rho_d/\lVert\mathbf u_i-\mathbf v_j\rVert)$. The default value is listed in Table~\ref{tab:shls_hyperparameters}. Given $P^{(\varepsilon)}$, define the scalar optimal value for color $c$ by

\begin{equation}
\begin{split}
 \Phi_\varepsilon^{(c)}(\mathbf X)
 &=\sum_{ij}P^{(\varepsilon)}_{ij}\widehat{D}^{(c)}_{ij}(\mathbf X)\\
 &\hspace{1.5em}+\varepsilon\sum_{ij}P^{(\varepsilon)}_{ij}\bigl(\log P^{(\varepsilon)}_{ij}-1\bigr).
\end{split}
\label{eq:soft_channel_value}
\end{equation}

The total entropy-regularized objective is the sum over the three colors,

\begin{equation}
 S_\varepsilon(\mathbf X)=\sum_{c\in\{R,G,B\}}\Phi_\varepsilon^{(c)}(\mathbf X).
 \label{eq:soft_total_value}
\end{equation}

We use $0\log0=0$. At the exact minimizing weights, the envelope theorem gives the row and column derivatives for one channel,

\begin{align}
 \nabla_{\mathbf u_i}\Phi_\varepsilon
 &=\sum_jP^{(\varepsilon)}_{ij}\frac{\mathbf u_i-\mathbf v_j}{\widehat{D}^{(c)}_{ij}},
 \label{eq:soft_row_gradient}\\
 \nabla_{\mathbf v_j}\Phi_\varepsilon
 &=\sum_iP^{(\varepsilon)}_{ij}\frac{\mathbf v_j-\mathbf u_i}{\widehat{D}^{(c)}_{ij}}.
 \label{eq:soft_column_gradient}
\end{align}

Only derivatives with respect to movable treeons and anti-treeons are used. Their contributions from all three colors are added. The entropy term has no explicit coordinate dependence, so these formulas require no differentiation of the minimizing weights.

Eq.~\eqref{eq:soft_assignment} requires the matching weights to sum to unity in each row and in each column. To approximate the minimizer $P^{(\varepsilon)}$ of Eq.~\eqref{eq:soft_assignment}, we introduce one Lagrange multiplier $f_i$ for each row constraint $\sum_jP_{ij}=1$ and one multiplier $g_j$ for each column constraint $\sum_iP_{ij}=1$. These multipliers are the row and column potentials, i.e., the dual variables of the two sets of marginal constraints. Stationarity of the Lagrangian with respect to $P_{ij}$ gives $P_{ij}=\exp[(f_i+g_j-\widehat{D}^{(c)}_{ij})/\varepsilon]$. The potentials $f_i$ and $g_j$ are fixed by the requirement that every row and every column of $P$ sum to one. Algorithm~\ref{alg:log_sinkhorn} computes them in the log domain. Starting from $f_i=g_j=0$, or from the values carried over from the previous SHLS update, it alternates $f_i=-\varepsilon\log\sum_j\exp[(g_j-\widehat{D}^{(c)}_{ij})/\varepsilon]$ for every row and $g_j=-\varepsilon\log\sum_i\exp[(f_i-\widehat{D}^{(c)}_{ij})/\varepsilon]$ for every column. The row update makes each row sum to one for the current $g$, and the column update makes each column sum to one for the current $f$. Since a column update can change the row sums, the two updates are repeated until the marginal error is at most $\tau_{\rm SK}$.

Normalizing the columns can change the row sums. For an iterate $P$, we therefore measure the largest deviation from unity among all row and column sums,

\begin{equation}
 \begin{split}
 e_{\rm marg}=\max\biggl\{&\max_i\left|\sum_jP_{ij}-1\right|,\\
 &\max_j\left|\sum_iP_{ij}-1\right|\biggr\}.
 \end{split}
 \label{eq:marginal_residual}
\end{equation}

The stopping criterion is $e_{\rm marg}\le\tau_{\rm SK}$, where $\tau_{\rm SK}$ is the prescribed upper bound on the marginal residual. The residual measures how accurately the row sums and column sums of the approximate weights equal one.

Let $\widetilde P$ denote the approximate matching weights obtained by Sinkhorn iteration. With $\widetilde P$ in place of $P^{(\varepsilon)}$ in Eqs.~\eqref{eq:soft_row_gradient} and~\eqref{eq:soft_column_gradient}, the sum over the three colors approximates $\nabla_{\mathbf X}S_\varepsilon$.

We use Adam \cite{Kingma2015} as a deterministic adaptive step rule. Let $\mathbf g_k$ be the vector of coordinate slopes at update $k$, and initialize $\mathbf m_0=\mathbf v_0=\mathbf0$. The complete update is

\begin{align}
 \mathbf m_{k+1}&=\beta_1\mathbf m_k+(1-\beta_1)\mathbf g_k,
 \label{eq:adam_first_moment}\\
 \widehat{\mathbf m}_{k+1}&=\frac{\mathbf m_{k+1}}{1-\beta_1^{k+1}},
 \label{eq:adam_corrected_first_moment}\\
 \mathbf v_{k+1}&=\beta_2\mathbf v_k+(1-\beta_2)\mathbf g_k^2,
 \label{eq:adam_second_moment}\\
 \widehat{\mathbf v}_{k+1}&=\frac{\mathbf v_{k+1}}{1-\beta_2^{k+1}},
 \label{eq:adam_corrected_second_moment}\\
 \mathbf X_{k+1}&=\mathbf X_k-\eta_k
 \frac{\widehat{\mathbf m}_{k+1}}
 {\sqrt{\widehat{\mathbf v}_{k+1}}+\epsilon_A}.
 \label{eq:adam_update}
\end{align}

All products, squares, divisions, and square roots in these equations act separately on each coordinate. The parameters $\beta_1$ and $\beta_2$ set how strongly the two running averages retain earlier slopes, $\eta_k$ is the move size, and $\epsilon_A$ prevents division by zero.

\subsection{Hard geometric alternating minimization}

HGAM uses exact Hungarian matchings. Each internal treeon or anti-treeon $a$ has three incident segments. Let $\mathcal N_a$ denote its weighted neighbor list. The neighbors of $a$ are the nodes at the other ends of its three incident segments, one per color channel. A color-$c$ quark or an anti-treeon is a neighbor if $a$ is a treeon, and an anti-quark or a treeon is a neighbor if $a$ is an anti-treeon. The list contains the distinct positions $\mathbf y_i$ of the neighbors. Write $m_a$ for the number of these positions. Write $w_i$ for the multiplicity of $\mathbf y_i$. The multiplicities are positive integers satisfying $\sum_iw_i=3$. Multiplicities above one arise when two or three of the incident segments reach the same position. One mechanism is that an anti-treeon and a treeon are connected in more than one color channel. The other mechanism is that distinct partner nodes occupy the same position. Two neighbor positions are identified when their separation is at most $\tau_{\rm GM}$, where $\tau_{\rm GM}$ is the criterion for coincident positions. The weighted list keeps all three segments and weights each distinct position by the number of segments that reach it. For fixed matchings and fixed positions of the other nodes, the optimal position of a treeon or anti-treeon is a weighted geometric median,

\begin{equation}
 \operatorname{GM}(\mathcal N_a)=
 \underset{\mathbf x\in\RR^3}{\operatorname{argmin}}
 \sum_{i=1}^{m_a}w_i\lVert\mathbf x-\mathbf y_i\rVert.
 \label{eq:geometric_median}
\end{equation}

We approximate it by the Weiszfeld update~\cite{Weiszfeld1937}

\begin{equation}
 \mathbf x^{(s+1)}=
 \frac{\sum_{i=1}^{m_a}w_i\mathbf y_i/
 \lVert\mathbf x^{(s)}-\mathbf y_i\rVert}
 {\sum_{i=1}^{m_a}w_i/
 \lVert\mathbf x^{(s)}-\mathbf y_i\rVert},
 \label{eq:weiszfeld}
\end{equation}

with at most $K_{\rm GM}$ iterations, stopping earlier when the displacement is at most $\tau_{\rm GM}$. Thus the numerical update approximates the minimizer in Eq.~\eqref{eq:geometric_median}. If an iterate coincides with $\mathbf y_k$, that point is a geometric median precisely when

\begin{equation}
 \left\lVert\sum_{i\ne k}w_i
 \frac{\mathbf y_i-\mathbf y_k}{\lVert\mathbf y_i-\mathbf y_k\rVert}
 \right\rVert\le w_k.
 \label{eq:geometric_median_vertex}
\end{equation}

Otherwise the iteration resumes after a displacement of magnitude $\tau_{\rm GM}$ along a prescribed nonzero direction. The direction and median initialization are implementation inputs. The exact objective is reevaluated after a trial node move, and the acceptance test controls any numerical increase.

The descent property of an ideal update follows directly. Fix the matchings $(\pi_R,\pi_G,\pi_B)$ that attain the exact length at $\mathbf X$. With these matchings held fixed, the length is

\begin{equation}
 H(\mathbf X)=\sum_{c}\sum_i D^{(c)}_{i,\pi_c(i)}(\mathbf X).
 \label{eq:hard_length_envelope}
\end{equation}

For an exact geometric-median move from $\mathbf X$ to $\mathbf X'$ with these matchings held fixed, followed by reassignment,

\begin{equation}
\begin{split}
 H(\mathbf X')&\leq\sum_{c}\sum_i D^{(c)}_{i,\pi_c(i)}(\mathbf X')\\
 &\leq\sum_{c}\sum_i D^{(c)}_{i,\pi_c(i)}(\mathbf X)=H(\mathbf X).
\end{split}
\label{eq:hgam_descent}
\end{equation}

This inequality describes the ideal behavior of exact alternating updates. In a numerical run, finite median iterations, stopping tolerances, and the acceptance allowance determine how closely the realized decrease approaches this bound. The length objective can have multiple local minima. The SHLS stage is designed to reduce trapping in poor local minima. This stage temporarily replaces the exact one-to-one assignment by an entropy-regularized soft matching, which smooths the optimization landscape during initialization before the exact Hungarian assignments are restored in the HGAM refinement. We further use multi-start in both SHLS+HGAM and the 100-restart AO reference to reduce the risk of local minima.

One alternating sweep visits every treeon and anti-treeon once and updates the current configuration after each accepted trial. The matching triple $(\pi_R,\pi_G,\pi_B)$ is held fixed only while the trial position of a single node is computed as a geometric median. After every trial the Hungarian algorithm recomputes $(\pi_R,\pi_G,\pi_B)$ together with the exact length $H$. A trial is kept when its exact length is at most the length before the trial plus $\tau_m$. Here $\tau_m$ (default $10^{-12}$, in the same units as $H$) is a numerical roundoff allowance that absorbs floating-point error and permits a trial that leaves the length essentially unchanged. After each sweep the best configuration found so far is replaced by the current configuration when the current length is at most the previous best length plus the same $\tau_m$. Let $K_H$ bound the number of sweeps $s=1,\ldots,K_H$ and $K_H^{\min}$ be the minimum number completed before stopping. After at least $K_H^{\min}$ sweeps, the three tests below are applied to the sweep that has just ended. The sweep loop terminates only if all three hold, in which case HGAM adopts the best configuration found so far as its final result. (i) The exact length has stopped decreasing significantly when $H^{\mathrm{start}}-H^{\mathrm{end}}\le\tau_L^{\mathrm{abs}}+\tau_L^{\mathrm{rel}}H^{\mathrm{end}}$, where $H^{\mathrm{start}}$ and $H^{\mathrm{end}}$ are the exact total lengths at the start and end of that sweep. The positive tolerances $\tau_L^{\mathrm{abs}}$ (default $10^{-9}$) and $\tau_L^{\mathrm{rel}}$ (default $10^{-12}$, per unit of length) supply an absolute floor and a relative allowance scaled by $H^{\mathrm{end}}$, respectively. (ii) The treeons and anti-treeons have stopped moving significantly when $\max\bigl\{\max_{1\le i\le N_t}\lVert\mathbf t_i^{\mathrm{end}}-\mathbf t_i^{\mathrm{start}}\rVert,\ \max_{1\le i\le N_{\bar t}}\lVert\bar{\mathbf t}_i^{\mathrm{end}}-\bar{\mathbf t}_i^{\mathrm{start}}\rVert\bigr\}\le\tau_X$, where $\mathbf t_i^{\mathrm{start}}$ and $\mathbf t_i^{\mathrm{end}}$ are the positions of treeon $t_i$, and $\bar{\mathbf t}_i^{\mathrm{start}}$ and $\bar{\mathbf t}_i^{\mathrm{end}}$ are the positions of anti-treeon $\bar t_i$, at the start and end of that sweep. The position tolerance $\tau_X$ (default $10^{-6}$, in length units) bounds the largest net displacement of any single node during that sweep, measured between the start and end of the same sweep. (iii) The discrete assignments have settled. The matching triple $(\pi_R,\pi_G,\pi_B)$ is unchanged over the last $q_\pi$ consecutive sweeps, including the sweep that has just ended, where the integer $q_\pi$ (default $2$) is the number of consecutive sweeps for which the triple must persist.

An optional pair-splitting search tests whether a coincident treeon--anti-treeon pair conceals a shorter arrangement. Let $\ell_0=\max\{1,L_{\rm box},L_{\rm ext}\}$, where $L_{\rm box}$ is the largest coordinate-box side length and $L_{\rm ext}$ is the largest external-coordinate span, all in the stated units. For an opposite-type pair closer than $r_c\ell_0$, where $r_c$ is the dimensionless coincidence-distance threshold, place the two nodes at displacements $\pm r_s\ell_0\mathbf e$ from a trial center, where $r_s$ is the dimensionless trial-split distance and $\mathbf e$ is a unit direction, then run HGAM without further splitting. Only a length decrease larger than $\tau_s$ is accepted.

Because the trial above may not be accepted, the search is repeated with different trial centers and different directions. The trial centers are tried first at the average position of all quarks and all anti-quarks, then at the midpoint of the coincident treeon--anti-treeon pair under consideration. The candidate directions are the direction from the average position of the quarks to the average position of the anti-quarks, used only when both quarks and anti-quarks are present and the two averages differ, and the principal axes and three Cartesian axes of the positions of all quarks and all anti-quarks. Each direction is used in both orientations, and when eigenvalues are degenerate the principal axes are fixed by a convention of the implementation. Because the search accepts the first trial that reduces the length by more than $\tau_s$, the result depends on the order of the trials. For stable reproducibility, the order is fixed. Coincident pairs are processed by increasing separation (ties by node index), and each pair is tried first at the average position of all quarks and anti-quarks and then at its midpoint, with the directions above tried for each center, until a trial is accepted or all trials are exhausted. If no quark or no anti-quark is present, the average-position direction is omitted and the search remains defined.

\begin{fixedalgorithm}
\refstepcounter{algorithm}\label{alg:hgam}
\noindent\textbf{Algorithm \thealgorithm. HGAM in one fixed count sector.}  Input: fixed external quarks and anti-quarks, counts, initial treeon and anti-treeon coordinates $\mathbf X$, the coordinate box, and the parameters in Table~\ref{tab:shls_hyperparameters}. $H(\mathbf X)$ is the exact three-color length from Algorithm~\ref{alg:hungarian}, $(\pi_R,\pi_G,\pi_B)$ are the three exact matchings, and $\operatorname{clip}_{\rm box}$ moves a point to the nearest point in the coordinate box.  Output: the shortest saved configuration, evaluated with exact assignments.\par\smallskip
\footnotesize
\begin{tabular}{@{}r p{0.88\linewidth}@{}}
\toprule
1 & Set $\mathbf X\leftarrow\operatorname{clip}_{\rm box}(\mathbf X)$. Use Algorithm~\ref{alg:hungarian} in all three colors to obtain $H$, every neighbor set $\mathcal N_a$, and the current $(\pi_R,\pi_G,\pi_B)$.  Store these as the current best. If there are no internal treeons or anti-treeons, return this configuration.\\
2 & \textbf{For} alternating sweep $s=1,\ldots,K_H$, save the coordinates and length at the start of the sweep.  \textbf{For} each treeon or anti-treeon $a$, set its trial position to $\operatorname{clip}_{\rm box}[\operatorname{GM}(\mathcal N_a)]$ and recompute $H$, all $\mathcal N_a$, and $(\pi_R,\pi_G,\pi_B)$.  Keep the trial when its length is at most the length before the trial plus $\tau_m$; otherwise restore the position of $a$, keeping the length, neighbor lists, and matchings from before the trial.\\
3 & After the alternating sweep, replace the saved best by the current configuration when the current length is at most the saved best length plus $\tau_m$.  After at least $K_H^{\min}$ sweeps, stop when the length decrease over the sweep is at most $\tau_L^{\rm abs}+\tau_L^{\rm rel}H$, the largest treeon or anti-treeon displacement is at most $\tau_X$, and $(\pi_R,\pi_G,\pi_B)$ is unchanged for $q_\pi$ consecutive sweeps.\\
4 & If pair splitting is enabled, enumerate opposite-type pairs within $r_c\ell_0$ and their trial centers and directions.  For each trial, displace the pair by $\pm r_s\ell_0$, run steps 1--3 without splitting, and keep the first result whose length is less than the saved best length minus $\tau_s$.  Make that result the current configuration and the saved best.  Repeat until no trial is kept or $N_tN_{\bar t}$ splits have been accepted.\\
5 & Return the saved best coordinates and their exact length.\\
\bottomrule
\end{tabular}
\end{fixedalgorithm}

\subsection{Complete search and comparison settings}\label{subsec:complete_search}

Each SHLS+HGAM start consists of $K_S=20$ SHLS updates followed by HGAM. At soft update $k=0,\ldots,K_S-1$, define $a_k=k/(K_S-1)$ and

\begin{align}
 \varepsilon_k&=\varepsilon_0(\varepsilon_f/\varepsilon_0)^{a_k},\label{eq:shls_temperature}\\
 \eta_k&=\eta_f+\tfrac12(\eta_0-\eta_f)[1+\cos(\pi a_k)].
 \label{eq:shls_schedules}
\end{align}

Here $\varepsilon_k$ is the entropy regularization parameter of Eq.~\eqref{eq:soft_assignment} used at the $k$-th SHLS update, and $\eta_k$ is the coordinate step size in the Adam update of Eq.~\eqref{eq:adam_update}. $\varepsilon_0,\varepsilon_f$ and $\eta_0,\eta_f$ are fixed endpoints of the two schedules. The approximate derivative obtained from the numerical Sinkhorn weights is clipped componentwise to $[-g_{\max},g_{\max}]$ and passed to the Adam update in Eq.~\eqref{eq:adam_update}. Every $q_E$ updates and at the final SHLS update, Algorithm~\ref{alg:hungarian} evaluates the exact length. Let $\mathbf X_{\rm in}$ be the shortest configuration found among these exact evaluations, including $\mathbf X_0$. HGAM starts from $\mathbf X_{\rm in}$. The pre-HGAM length $H(\mathbf X_{\rm in})$ and the post-HGAM length obtained from that same input measure the change produced by HGAM within the trajectory.

\begin{fixedalgorithm}
\refstepcounter{algorithm}\label{alg:combined}
\noindent\textbf{Algorithm \thealgorithm. SHLS+HGAM and optional count reduction.}  Input: fixed external quarks and anti-quarks, a set of count sectors (one count sector or several), the number of starts per count sector, the coordinate box, and Table~\ref{tab:shls_hyperparameters}.  Output: a selected candidate, its count sector and reduced sector, and its length and exact matchings.\par\smallskip
\footnotesize
\begin{tabular}{@{}r p{0.88\linewidth}@{}}
\toprule
1 & For each count sector, set the sector best length to $+\infty$.  For each independent start, draw $\mathbf X_0$ uniformly from the coordinate box, set the Adam moments and the Sinkhorn potentials $f,g$ to zero, evaluate $H(\mathbf X_0)$, and save $\mathbf X_0$ and $H(\mathbf X_0)$ as the start's shortest saved configuration.  If there are no internal treeons or anti-treeons, save this configuration for the sector and skip steps 2--4.\\
2 & \quad \textbf{For} $k=0,\ldots,K_S-1$, compute $\varepsilon_k$ and $\eta_k$ from Eqs.~\eqref{eq:shls_temperature} and~\eqref{eq:shls_schedules}.  For each color, run Algorithm~\ref{alg:log_sinkhorn} from its potentials at the previous update and use Eq.~\eqref{eq:regularized_distance} to obtain $\widetilde P$ and the coordinate derivative of Eqs.~\eqref{eq:soft_row_gradient} and~\eqref{eq:soft_column_gradient} with $\widetilde P$ in place of $P^{(\varepsilon)}$.  Add the three color contributions, clip each component to $[-g_{\max},g_{\max}]$, apply Eqs.~\eqref{eq:adam_first_moment}--\eqref{eq:adam_update}, and clip the coordinates to the coordinate box.\\
3 & \quad Whenever $k+1$ is a multiple of $q_E$, and at $k=K_S-1$, evaluate the exact length with Algorithm~\ref{alg:hungarian} and replace the start's shortest saved configuration when that length is smaller.\\
4 & \quad Apply Algorithm~\ref{alg:hgam} to this start's shortest saved configuration $\mathbf X_{\rm in}$.  If the returned length is smaller than the sector's best length, update the sector's best result.\\
5 & After all starts and sectors, select among the sector-best candidates using the tie rule in Section~\ref{subsec:network}. Save the selected count sector. If one count sector is declared, return its coordinates, length, and exact matchings without count reduction.\\
6 & If several count sectors are declared, test deletion of opposite-type pairs closer than $r_d\ell_0$ and rerun HGAM in each trial reduced sector. Accept a deletion when the new length is at most the previous length plus $\tau_d^{\rm abs}\ell_0+\tau_d^{\rm rel}|H|$. Update the current coordinates, length, and matchings after every accepted deletion. Continue until no deletion is accepted, then return the final configuration together with its count sector and reduced sector.\\
\bottomrule
\end{tabular}
\end{fixedalgorithm}

\begin{table*}[!t]
\centering
\caption{Core SHLS+HGAM settings. The full stopping, singularity, splitting, and reduction controls are retained in Table~\ref{tab:shls_hyperparameters}. The coordinate box and dimensional conventions are described in the text.}
\label{tab:core_settings}
\small
\begin{tabular}{@{}p{0.27\linewidth}p{0.22\linewidth}p{0.43\linewidth}@{}}
\toprule
Control & Value & Role \\
\midrule
Starts per sector & $1$ or $10$ & Compare independent initial coordinates in each declared sector. \\
$K_S$ & $20$ & Initialize HGAM through soft matching. \\
$\varepsilon_0,\varepsilon_f$ & $0.5,0.05$ & Control the initial and final matching diffuseness. \\
$\eta_0,\eta_f$ & $0.10,0.02$ & Control the initial and final SHLS coordinate step. \\
$q_E$ & $5$ & Retain the shortest configuration found by exact checks. \\
$K_H$ & $200$ & Limit the final alternating refinement. \\
\bottomrule
\end{tabular}
\end{table*}

If one count sector is declared, step 5 of Algorithm~\ref{alg:combined} terminates before count reduction. When several count sectors are declared, the search is restricted to $\mathcal C(Q)$, while accepted pair deletions can produce a reduced sector. The count sector and the reduced sector are distinct quantities. Eq.~\eqref{eq:treeon_problem} describes the minimum over the declared count sectors.

The default values summarized in Table~\ref{tab:shls_hyperparameters} of Appendix~\ref{app:implementation} refer to the coordinate units used in the calculations. The regularization parameter $\varepsilon$ and coordinate step sizes have units of length, while $\rho_d$ has units of length squared. Absolute thresholds used directly in length or displacement comparisons have units of length. Coefficients multiplying $\ell_0$, marginal residuals, and relative tolerances are dimensionless. The numerical search is defined in these coordinate units. Rescaling the coordinates requires rescaling the dimensional parameters by the same factor.

Pure HGAM omits steps 2 and 3 of Algorithm~\ref{alg:combined} and applies Algorithm~\ref{alg:hgam} directly to $\mathbf X_0$.

Every length presented is evaluated from exact Hungarian pairings. More generally, an AO-MC result is the shortest length found among the stated finite set of starts. Each such value is an upper bound on the global minimum within its count sector.

\subsection{\aoref{} reference search}

In AO-MC, alternating means that a Hungarian matching and a gradient descent alternate in every iteration. Away from coincident positions of external quarks, anti-quarks, treeons, and anti-treeons, the exact length is smooth wherever a single pairing remains optimal. It can be nonsmooth when optimal pairings change or a segment contracts to zero length. The AO-MC stage updates the treeon and anti-treeon coordinates using finite differences of the exact assignment objective. For every coordinate $X_{a\mu}$ of a treeon or anti-treeon, where $a=1,\ldots,N_t+N_{\bar t}$ and $\mu\in\{x,y,z\}$, the AO-MC stage uses the forward difference

\begin{equation}
 g_{a\mu}=\frac{L_{\mathrm{exact}}(\mathbf X+h\mathbf e_{a\mu})-L_{\mathrm{exact}}(\mathbf X)}{h},
 \label{eq:hard_gradient}
\end{equation}

with perturbation $h$ and unit coordinate vector $\mathbf e_{a\mu}$. Each evaluation in Eq.~\eqref{eq:hard_gradient} invokes Algorithm~\ref{alg:hungarian} afresh in all three color channels. Each AO-MC iteration alternates the exact assignment and a coordinate update. The Hungarian algorithm solves the assignment at the current positions and gives the exact length, and one Adam update then moves the coordinates using the finite-difference slope of Eq.~\eqref{eq:hard_gradient}. The matching is therefore recomputed at every iteration.

The same Adam equations~\eqref{eq:adam_first_moment}--\eqref{eq:adam_update} use the finite-difference vector in place of the SHLS direction. Appendix~\ref{app:ao_reference} describes both the Adam updates and the terminal HGAM refinement for each start. The resulting reference remains a finite search value. For \aoref{}, each of the 100 Adam trajectories in a given sector ends with HGAM. The shortest of the 100 refined lengths defines the sector reference.

\section{Validation and benchmarks}\label{sec:validation}

The analytic checks are performed on the rectangle and the twisted triangular prism before the numerical benchmarks. These two geometries, whose exact lengths follow from analytic formulas, test the length evaluation and the comparison among count sectors. The benchmark with fixed treeon and anti-treeon counts then tests coordinates and connections, and the benchmark with several count sectors adds selection among count sectors.

\subsection{\texorpdfstring{Check against analytic formulas for the rectangle}{Check against analytic formulas for the rectangle}}\label{subsec:rectangle}

\begin{figure*}[!t]
\centering
\includegraphics[width=.95\linewidth]{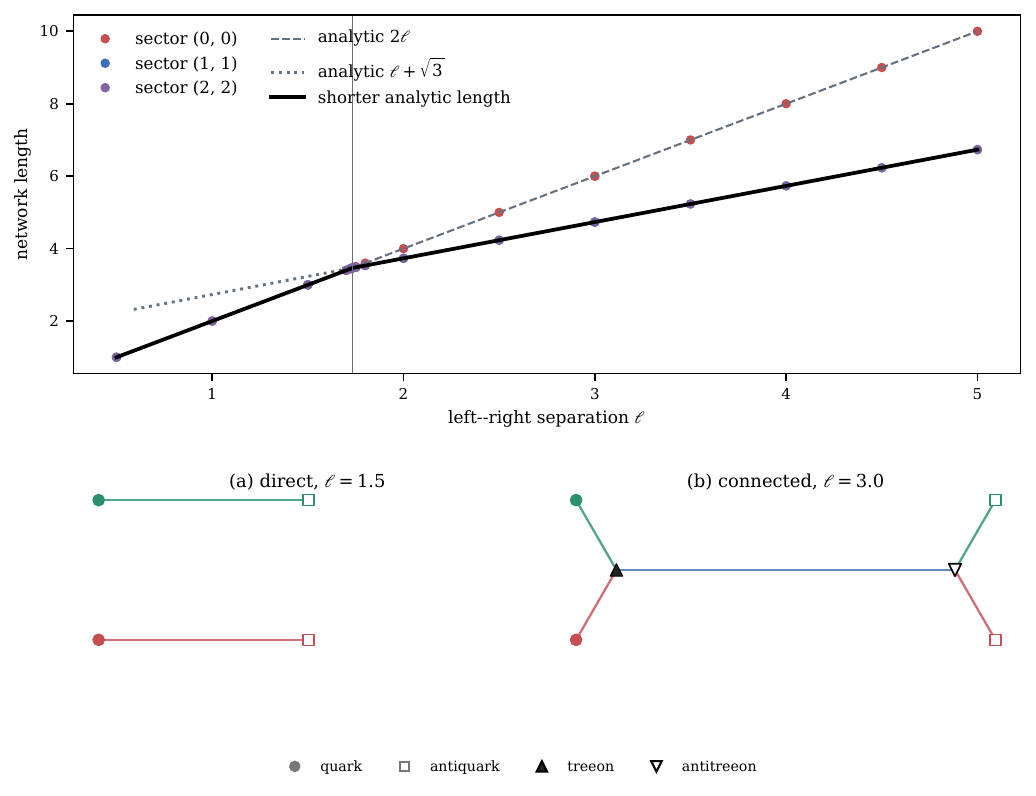}
\caption{Rectangle geometry. The top panel shows colored points for the numerical lengths in each tested count sector. The $(0,0)$ points lie above the $(1,1)$ and $(2,2)$ points, which coincide.  The dashed and dotted lines are Eqs.~\eqref{eq:rectangle_direct_length} and~\eqref{eq:rectangle_branches}, respectively. The connected-branch line is clipped to its valid range $\ell\geq1/\sqrt3$. The black line is the shorter of the two analytic branches. Colored sector values are finite-search results, which can reproduce a lower-count geometry through coincident pairs.  The vertical line marks their equality at $\ell=\sqrt3$.  The bottom panel shows exact direct and connected configurations in the physical plane, drawn at the same scale.  Filled circles are quarks, open squares are anti-quarks, filled triangles are treeons, and open triangles are anti-treeons. The agreement of the solver points with the shorter of the analytic branches is the check that the search finds a known branch.}
\label{fig:rectangle_application}
\end{figure*}

To pose the problem, we fix the vertical side of a planar rectangle at unit length and increase its horizontal side $\ell$, asking how the shortest admissible four-quark string network changes with $\ell$. Fig.~\ref{fig:rectangle_application} shows the geometry, the competing configurations, and the resulting length branches. Place two quarks at $(0,\pm1/2,0)$ and two anti-quarks at $(\ell,\pm1/2,0)$. The direct arrangement contains two separate quark--anti-quark segments and has length

\begin{equation}
 L_{2M}=2\ell.
 \label{eq:rectangle_direct_length}
\end{equation}

For the nondegenerate connected branch, one treeon and one anti-treeon lie on the $x$ axis at

\begin{align}
 x_t&=\frac{1}{2\sqrt3},
 \label{eq:rectangle_treeon_position}\\
 x_{\bar t}&=\ell-\frac{1}{2\sqrt3},
 \label{eq:rectangle_antitreeon_position}\\
 L_{4Q}^{\rm conn}&=\ell+\sqrt3.
 \label{eq:rectangle_branches}
\end{align}

Both the treeon and the anti-treeon have $y=z=0$. Eqs.~\eqref{eq:rectangle_treeon_position}--\eqref{eq:rectangle_branches} apply for $\ell\geq1/\sqrt3$, when $x_t\leq x_{\bar t}$. The length at the stated coordinates is

\begin{equation}
 L_{\rm coord}=4/\sqrt3+|\ell-1/\sqrt3|,
 \label{eq:rectangle_coordinate_length}
\end{equation}

which reduces to Eq.~\eqref{eq:rectangle_branches} only in this range. At the lower limit, the treeon and the anti-treeon coincide.

The branches cross at $\ell=\sqrt3$. The direct arrangement is shorter below this crossing, and the connected branch is shorter above it. A nonzero count sector can also represent the direct arrangement through coincident treeon--anti-treeon pairs. Thus a count-sector minimum need not equal the nondegenerate connected-branch length. Over the sampled range, the shortest numerical lengths agree with the shorter analytic branch, providing a check of length evaluation and sector comparison.

\subsection{\texorpdfstring{Check against analytic formulas for the twisted triangular prism}{Check against analytic formulas for the twisted triangular prism}}\label{subsec:analytic_check}

\begin{figure*}[!t]
\centering
\includegraphics[width=.95\linewidth]{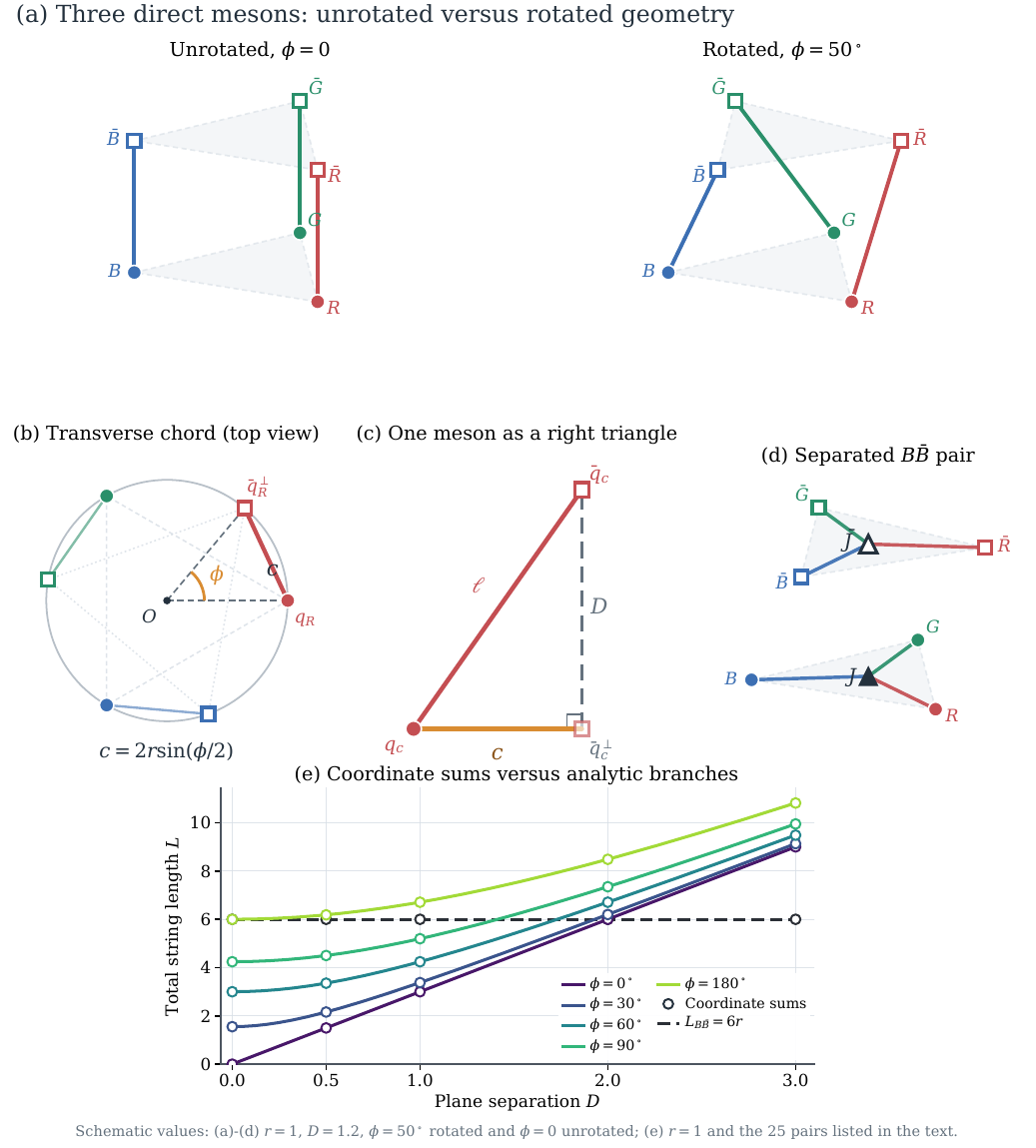}
\caption{Geometric construction for the analytic check in Section~\ref{subsec:analytic_check}.
(a) Direct meson construction in the two orientations of the twisted triangular prism, unrotated ($\phi=0$, left) and rotated ($\phi=50^\circ$, right). Corresponding external quarks and anti-quarks are joined by three direct meson segments between the parallel equilateral triangles.
(b) Projection along the plane normal gives the chord in Eq.~\eqref{eq:transverse_chord}.
(c) The chord and plane separation form the perpendicular legs of a right triangle, giving the single-segment and total lengths in Eqs.~\eqref{eq:single_meson_length} and~\eqref{eq:three_meson_analytic}.
(d) The treeon and the anti-treeon are at their triangle centers, giving Eq.~\eqref{eq:separated_baryon_length}. Filled circles and open squares denote quarks and anti-quarks, respectively. Filled and open triangles denote the treeon and anti-treeon. Gray dashed triangle edges and dimension guides are construction lines. Colored solid lines are flux segments. The analytic crossing is given by Eq.~\eqref{eq:analytic_crossing}. (e) Three-meson lengths from direct coordinate sums (open circles) compared with the analytic branch (solid curves) for $r=1$ and $\phi\in\{0^\circ,30^\circ,60^\circ,90^\circ,180^\circ\}$. The horizontal dashed line and the matching open circles show the separated-pair branch $L_{B\bar B}=6r$. }
\label{fig:ivc_geometry}
\end{figure*}

Consider a twisted triangular prism built from two congruent equilateral triangles of circumradius $r$, so each vertex lies at a distance $r$ from its triangle center. The triangles lie in parallel $xy$ planes separated along the normal by a distance $D$, and their centers have the same $x$ and $y$ coordinates. The upper triangle is rotated by an angle $\phi$ about the common normal through the centers relative to the lower triangle. Three quarks occupy the vertices of the lower triangle and three anti-quarks occupy the vertices of the upper triangle. Fig.~\ref{fig:ivc_geometry} illustrates this geometry. We first check whether the coordinate-based length evaluation reproduces two branches whose lengths can be derived directly from the geometry.

For $k=0,1,2$ labeling $R,G,B$, choose

\begin{align}
 \theta_k&=2\pi k/3,
 \label{eq:triangle_angles}\\
 \mathbf q_k&=(r\cos\theta_k,r\sin\theta_k,0),
 \label{eq:triangle_quark_coordinates}\\
 \bar{\mathbf q}_k&=(r\cos(\theta_k+\phi),r\sin(\theta_k+\phi),D).
 \label{eq:triangle_antiquark_coordinates}
\end{align}

Projection onto the lower plane gives the transverse chord between corresponding external quarks and anti-quarks,

\begin{equation}
 c=2r\sin(\phi/2).
 \label{eq:transverse_chord}
\end{equation}

The chord is perpendicular to the plane separation $D$, so each direct quark--anti-quark segment has length

\begin{equation}
 \ell=\sqrt{D^2+c^2}.
 \label{eq:single_meson_length}
\end{equation}

All three segments have the same length, giving

\begin{equation}
L_{3\mathrm{M}}(D,\phi)=3\ell=3\sqrt{D^2+4r^2\sin^2(\phi/2)}. \label{eq:three_meson_analytic}
\end{equation}

For the separated baryon--anti-baryon arrangement, the treeon and the anti-treeon lie at the centers of their equilateral triangles. Each of the six incident segments has length $r$, giving

\begin{equation}
 L_{B\bar B}=6r.
 \label{eq:separated_baryon_length}
\end{equation}

No segment connects the treeon and the anti-treeon in this arrangement. Equating the two branch lengths gives

\begin{equation}
 D_c(\phi)=2r\cos(\phi/2),\qquad 0\leq\phi\leq\pi.
 \label{eq:analytic_crossing}
\end{equation}

Among these two branches, the three-meson arrangement is shorter for $D<D_c$, and the separated baryon--anti-baryon arrangement is shorter for $D>D_c$.

To make the length check reproducible, we directly sum distances at these prescribed coordinates for $r=1$, $D\in\{0,0.5,1,2,3\}$, and $\phi\in\{0,\pi/6,\pi/3,\pi/2,\pi\}$. Across these 25 parameter pairs, the maximum absolute discrepancy between coordinate sums and the two branch formulas is $8.9\times10^{-16}$ in the stated length units. The maximum relative discrepancy is $2.1\times10^{-16}$ over nonzero branch lengths. Fig.~\ref{fig:ivc_geometry}(e) compares the coordinate-summed lengths (open circles) with the analytic branches (curves). The direct length at $D=\phi=0$ is exactly zero and is excluded from relative division.

\subsection{\texorpdfstring{Fixed treeon and anti-treeon counts}{Fixed treeon and anti-treeon counts}}\label{subsec:fixed_counts}

This benchmark tests how accurately the method optimizes coordinates and connections when the treeon and anti-treeon counts are prescribed. The sample consists of 100 configurations generated at random. Each configuration contains only quarks and anti-quarks as external sources. Their positions and color labels are the randomized data, while no treeon or anti-treeon is part of the generated configuration. The quark and anti-quark numbers in every configuration satisfy the triality condition $M-N\in3\mathbb Z$ implied by Eq.~\eqref{eq:triality_balance}. The treeon and anti-treeon counts are fixed, so this benchmark tests only treeon and anti-treeon positions and flux connections. For each instance the treeon and anti-treeon counts are drawn uniformly from $\{4,\ldots,9\}$ and the three quark counts from $\{1,\ldots,5\}$. The anti-quark counts then follow from the color balance in Eq.~\eqref{eq:color_balance}. Configurations with a negative anti-quark number or with at least twenty quarks and anti-quarks are rejected. The positions of all quarks and anti-quarks lie on the integer grid $\{0,\ldots,5\}^3$. For every instance, \aoref{} defines the reference length $L_{\rm ref}$. For a length $L$ obtained by a method under consideration and a positive reference length $L_{\rm ref}$, we report the nonnegative relative excess

\begin{equation}
 \delta=\max\left(0,\frac{L-L_{\rm ref}}{L_{\rm ref}}\right).
 \label{eq:relative_excess}
\end{equation}

By construction, this one-sided excess is nonnegative and equals zero for every result at or below the reference. Positive values measure the relative amount by which the optimized length exceeds $L_{\rm ref}$. For an effective length tolerance $\tau_{\rm hit}(L_{\rm ref})\geq0$, a `reference hit' satisfies

\begin{equation}
 L-L_{\rm ref}\leq\tau_{\rm hit}(L_{\rm ref}).
 \label{eq:reference_hit}
\end{equation}

Here $\tau_{\rm hit}(L_{\rm ref})$ is an absolute tolerance or a relative criterion. The reference-hit counts in Table~\ref{tab:fixed_summary} use $\tau_{\rm hit}=0$. A result whose optimized length is at or below $L_{\rm ref}$ counts as a hit. The counts within $0.1\%$ and within $1\%$ apply the same criterion at $\tau_{\rm hit}=0.001$ and $\tau_{\rm hit}=0.01$, respectively.

\begin{table*}[!t]
\centering
\caption{Benchmark summary for fixed treeon and anti-treeon counts.  The three accuracy columns give numbers of problems, out of 100.  The reference-hit counts are the numbers of problems whose one-sided excess in Eq.~\eqref{eq:relative_excess} is zero, that is, whose optimized length is at or below the reference. The remaining accuracy columns use Eq.~\eqref{eq:relative_excess}. Mean and maximum are percentages.}
\label{tab:fixed_summary}
\footnotesize
\begin{tabular}{@{}lrrrrrr@{}}
\toprule
Method & Starts & Reference hits & Within 0.1\% & Within 1\% & Mean excess & Maximum excess \\
\midrule
SHLS+HGAM & 1  & 27 & 33 & 43 & 2.920\% & 24.126\% \\
SHLS+HGAM & 10 & 76 & 83 & 94 & 0.197\% & 5.605\% \\
HGAM      & 10 & 70 & 80 & 91 & 0.248\% & 3.681\% \\
\bottomrule
\end{tabular}
\end{table*}

Table~\ref{tab:fixed_summary} shows the main restart effect. Increasing SHLS+HGAM from one to ten starts raises the number of reference hits from 27 to 76 and reduces the mean excess from 2.92\% to 0.197\%. The improvement with additional starts shows that the optimized length depends on which local arrangement is reached. Multiple independent starts explore different local basins, which geometric refinement then improves.

The pure-HGAM control uses exactly the same ten initial coordinate arrays for every problem. Comparing the shortest result for each problem, SHLS+HGAM is shorter in 11 cases, pure HGAM is shorter in 9, and the optimized lengths differ by at most $10^{-10}L_{\rm ref}$ in the remaining 80 instances. Across all 1000 same-start pairs, the corresponding counts are 331, 216, and 453. The mean excess decreases by 0.051 percentage points, from 0.248\% to 0.197\%. The maximum excess increases from 3.681\% to 5.605\%. Total runtime increases from 384.6~s to 417.5~s, approximately 8.6\%. At the common restart count of ten, SHLS+HGAM therefore exchanges an 8.6\% runtime increase for the change in excess described above. The 1000 trajectory pairs consist of ten starts on each of the 100 configurations. We use this comparison to distinguish the effect of SHLS initialization from that of the HGAM relaxation shared by both methods.

\begin{figure*}[!t]
\centering
\includegraphics[width=.95\linewidth]{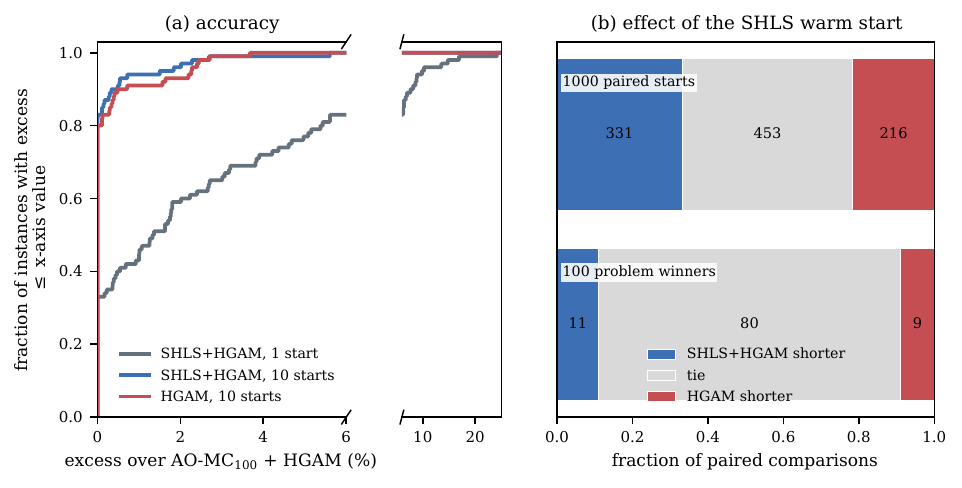}
\caption{Benchmark with fixed treeon and anti-treeon counts.  (a) For each method and restart count, the curve gives the cumulative fraction of the 100 problems whose optimized length exceeds that of \aoref{} by no more than the horizontal-axis percentage.  The broken horizontal axis preserves both the accurate majority and the full one-start tail.  (b) Paired comparison of SHLS+HGAM and pure HGAM.  The upper bar compares all 1000 same-coordinate starts. The lower bar compares the shortest of ten starts for each of the 100 problems.  Numbers inside the bars are counts.  In both bars the blue segment on the left counts the cases in which SHLS+HGAM is shorter, the gray segment in the middle counts ties, and the red segment on the right counts the cases in which pure HGAM is shorter. The benchmark contains 100 instances with fixed treeon and anti-treeon counts, each solved with ten independent starts per method from identical initial coordinates, against the \aoref{} reference of 100 Adam starts followed by HGAM. The measured total runtimes are $417.5\,\mathrm{s}$ for SHLS+HGAM and $384.6\,\mathrm{s}$ for pure HGAM, and with ten starts 94 of the 100 instances lie within $1\%$ of the reference.}
\label{fig:fixed_benchmark}
\end{figure*}

\begin{figure}[!htbp]
\centering
\includegraphics[width=.95\linewidth]{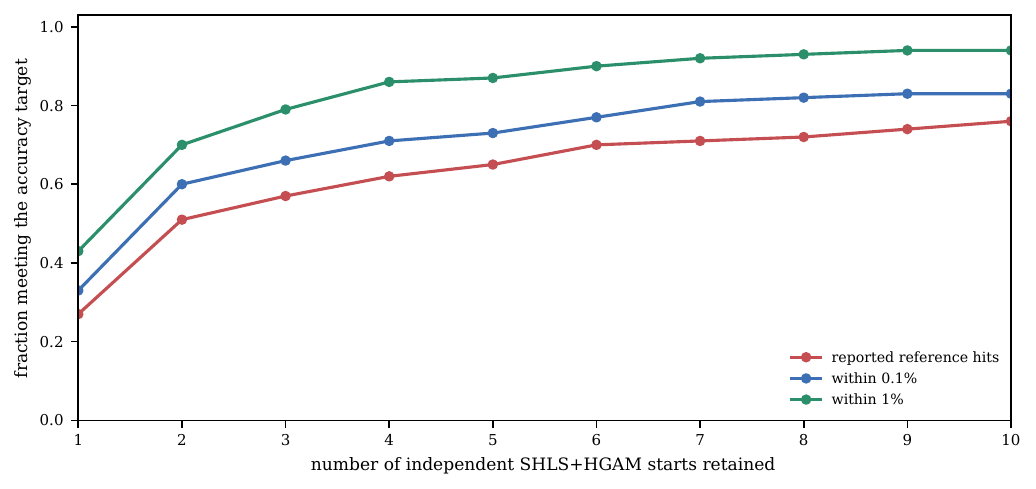}
\caption{Benefit of independent SHLS+HGAM starts.  Each curve gives the fraction of the 100 instances with fixed treeon and anti-treeon counts whose shortest result after $k$ starts is a reference hit or has relative excess below the stated threshold.  From bottom to top the curves are the reference hits, the results within $0.1\%$, and the results within $1\%$.}
\label{fig:restarts}
\end{figure}

Fig.~\ref{fig:fixed_benchmark} summarizes this comparison. The ten independent starts of each problem show how SHLS+HGAM benefits from additional initial configurations. Fig.~\ref{fig:restarts} shows, for every $k=1,\ldots,10$, the fraction of instances meeting each accuracy target after keeping the shortest of the first $k$ results. Different starts can converge to different connection graphs even when the external quarks and anti-quarks have identical positions.

\begin{figure*}[!t]
\centering
\includegraphics[width=.95\linewidth]{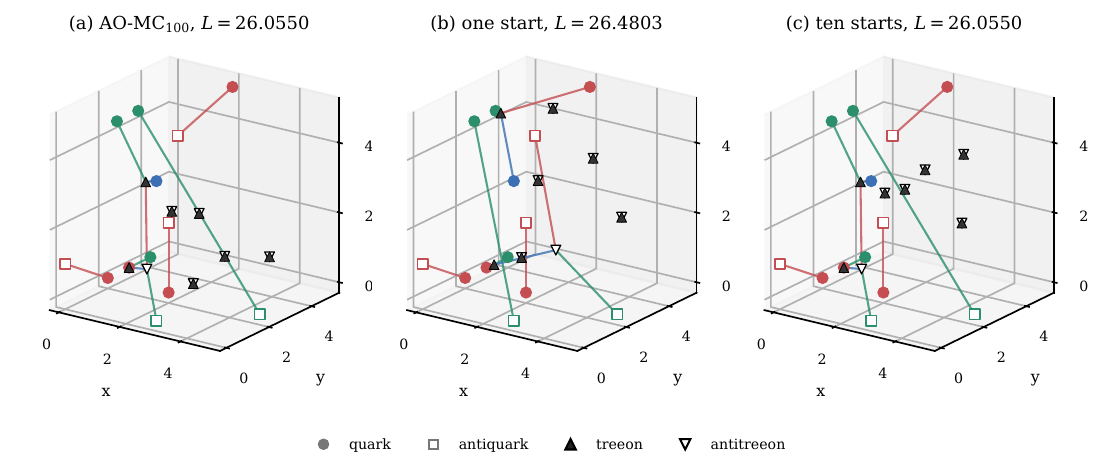}
\caption{Exact configurations for a representative instance with fixed treeon and anti-treeon counts.  All panels use the same positions of the external quarks and anti-quarks, the same axes, and the same viewing direction.  They show the \aoref{} reference, one SHLS+HGAM start, and the shortest of ten SHLS+HGAM starts.  Red, green, and blue lines show the exact color matchings.  As indicated by the legend, filled circles are quarks, open squares are anti-quarks, filled upward-pointing triangles are treeons, and open downward-pointing triangles are anti-treeons.  Because this benchmark enforces the treeon and anti-treeon counts, opposite-type triangles may coincide and form zero-length pairs. Removing such pairs can reveal the same lower-count geometry in differently labeled configurations.}
\label{fig:benchmark_examples}
\end{figure*}

Fig.~\ref{fig:benchmark_examples} makes the comparison concrete for a single instance. All three panels share the same positions of the external quarks and anti-quarks and the same viewing direction, so changes in length and matching graph can be compared directly across the reference, one start, and ten starts.

\subsection{\texorpdfstring{Search over treeon and anti-treeon counts}{Search over treeon and anti-treeon counts}}\label{subsec:variable_counts}

This benchmark adds comparison among several count sectors to the coordinate and matching search.

The second benchmark contains 50 configurations, generated at random, that contain only quarks and anti-quarks as external sources and for which several count sectors in $\mathcal C(Q)$ are admissible. This test requires both continuous optimization and comparison among count sectors. For each configuration a common color imbalance $\delta$ is drawn from $\{-2,-1,0,1,2\}$ and the three quark counts from $\{1,\ldots,4\}$, with $N_{\bar c}=N_c-\delta$. Draws with a negative anti-quark count or with more than twelve quarks and anti-quarks are rejected. The positions of the quarks and anti-quarks are drawn uniformly from $[0,8]^3$ and rounded to four decimals. Ten-start SHLS+HGAM gives 42 reference hits against \aoref{}, is within 0.1\% in 48 cases, within 1\% in 49, and within 5\% in all 50. The mean excess is 0.0597\%, with a maximum of 2.15\%.

\begin{figure*}[!t]
\centering
\includegraphics[width=.95\linewidth]{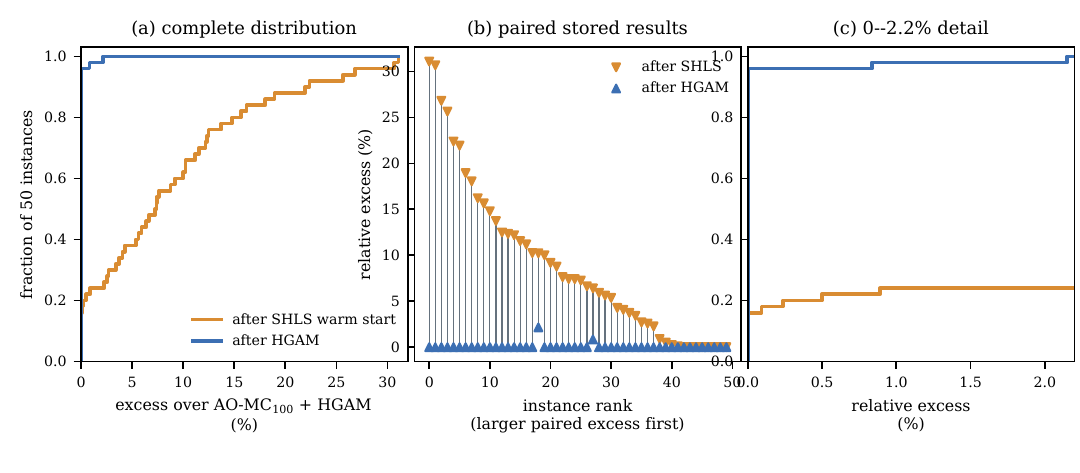}
\caption{SHLS-stage and HGAM-stage results for the 50 instances with several count sectors. (a) Complete excess distributions. (b) SHLS-stage and HGAM-stage values paired for the same configuration of external quarks and anti-quarks and displayed with larger paired excess first. Each plotted pair is aggregated over restarts and count sectors, pooling the restart and count-sector information. (c) Magnified distributions over the 0--2.2\% range, using the same stage values as in (a). Orange and blue denote the SHLS and HGAM stages, respectively.  In (a) and (c) the SHLS-stage curve lies below the HGAM-stage curve. The benchmark contains 50 instances with several admissible count sectors, ten independent starts each, and the same \aoref{} reference. 48 of the 50 results lie within $0.1\%$ of the reference and 49 within $1\%$.}
\label{fig:variable_benchmark}
\end{figure*}

Fig.~\ref{fig:variable_benchmark} displays the SHLS-stage and HGAM-stage values for the 50 instances with several count sectors. A connector joins the SHLS-stage and HGAM-stage values obtained for the same configuration of external quarks and anti-quarks. Each plotted value is a stage summary pooled over restarts and count sectors, without any indication of which restart or count sector produced it. The pairs compare the SHLS-stage and HGAM-stage distributions for each configuration of external quarks and anti-quarks.

\section{\texorpdfstring{Main application: cooperative rearrangement in a seven-source system}{Main application of cooperative rearrangement in a seven-source system}}\label{sec:seven_source}

\begin{figure*}[!t]
\centering
\includegraphics[width=.95\linewidth,height=.60\textheight,keepaspectratio]{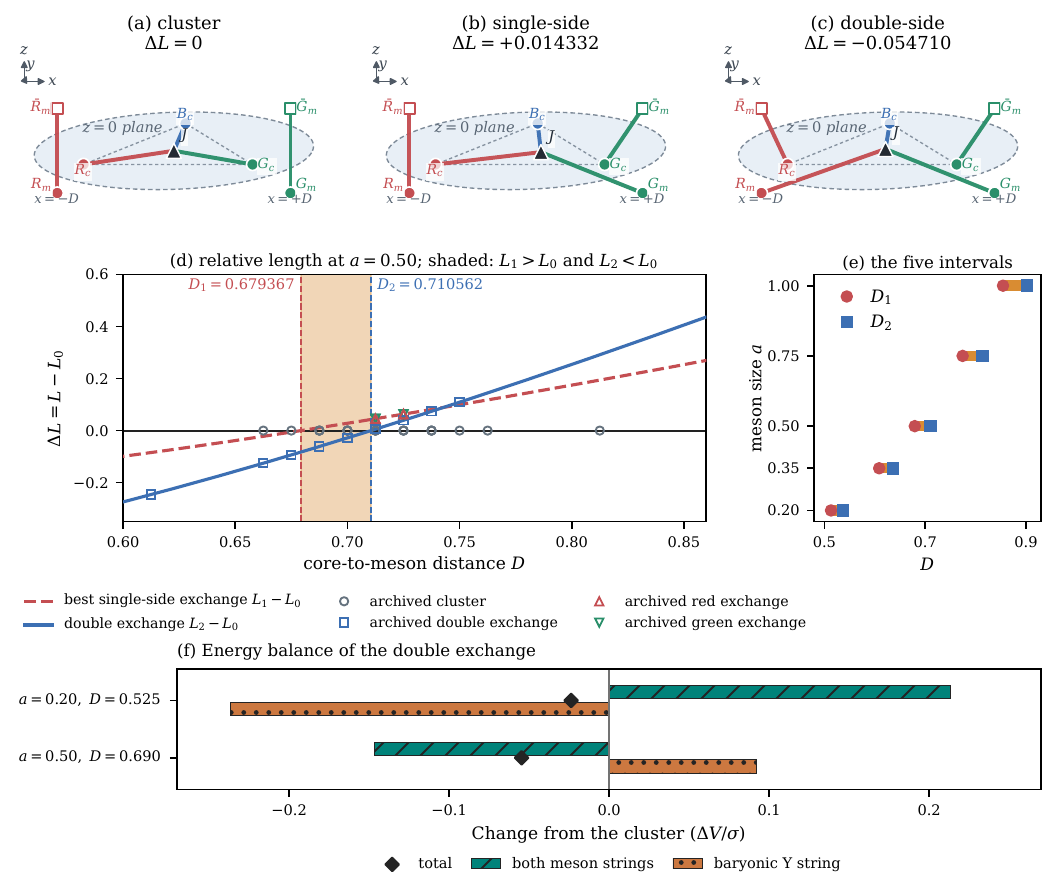}
\caption{Cooperative rearrangement of seven static sources. (a)--(c) The original cluster, one single-side exchange, and the double exchange at $(a,D)=(0.50,0.69)$. Filled circles mark quarks, open squares anti-quarks, and the solid black triangle the movable treeon. In (a)--(c), the shaded disk, drawn as an ellipse in this oblique view, and the dashed triangle mark the plane $z=0$ containing the three core quarks $R_c$, $G_c$, and $B_c$. The two mesons are the vertical segments at $x=\pm D$ and $y=0$, parallel to the $z$ axis with their midpoints on that plane. The symbols $R_m$ and $G_m$ denote their quark ends and $\bar R_m$ and $\bar G_m$ their anti-quark ends. The small triad gives the $x$, $y$, and $z$ directions. (d) Energy differences from the cluster in units of string tension at $a=0.50$. In the shaded interval the best single-side exchange (red) costs energy and the double exchange (blue) lowers the energy. Open symbols show previously computed solver results. (e) The five intervals, with circles at $D_1$ and squares at $D_2$. (f) Length changes of the two meson strings together and of the baryonic Y string for the double exchange. The diamond marks their sum. Each row uses the cluster at the same source positions as its reference. The upper row is $(a,D)=(0.20,0.525)$ and the lower row is $(a,D)=(0.50,0.69)$. All lengths are in units of the core side.}
\label{fig:f3_seven_source}
\end{figure*}

We combine an RGB baryonic core with two additional quark--anti-quark pairs. We denote the red, green, and blue core quarks by $R_c$, $G_c$, and $B_c$, respectively. The core is an equilateral triangle of side length one in the plane $z=0$, with coordinates

\begin{equation}
 \begin{aligned}
 \mathbf q_{R_c}&=(-1/2,-1/(2\sqrt3),0),\\
 \mathbf q_{G_c}&=(1/2,-1/(2\sqrt3),0),\\
 \mathbf q_{B_c}&=(0,1/\sqrt3,0).
 \end{aligned}
 \label{eq:baryon_core_coordinates}
\end{equation}

For $c=R,G$, set $s_R=-1$ and $s_G=1$. We denote the red and green quarks of the two added pairs by $R_m$ and $G_m$, respectively, and their anti-quarks by $\bar R_m$ and $\bar G_m$. The additional external quarks and anti-quarks are

\begin{align}
 \mathbf q_{c_m}&=(s_cD,0,-a/2),
 \label{eq:baryon_meson_quark_coordinates}\\
 \bar{\mathbf q}_{c_m}&=(s_cD,0,a/2).
 \label{eq:baryon_meson_antiquark_coordinates}
\end{align}

Thus $D$ is the distance from the core center to either meson center. The two meson centers are separated by $2D$, and each quark is separated from its anti-quark by $a$. The subscripts $c$ and $m$ distinguish the core quarks from the meson quarks and anti-quarks. We first compare all twenty possible single-treeon pairings. Choosing which three of the five external quarks attach to the treeon gives $\binom{5}{3}=10$ choices, and pairing the remaining two quarks with the two anti-quarks gives $2!=2$ choices, for $20$ pairings in total. Appendix~\ref{app:high_sector} compares the four fixed-color sectors $(1,0)$, $(2,1)$, $(3,2)$, and $(4,3)$ at seven specified geometries. The grid of parameters $(a,D)$ consists of all $5\times361=1805$ pairs with $D=0.3000,0.3025,\ldots,1.2000$ (361 equally spaced values with step $0.0025$) and $a\in\{0.20,0.35,0.50,0.75,1.00\}$ (five values). On this grid, the shortest length among the twenty possible single-treeon pairings is attained by two graphs. In the `cluster' graph (Fig.~\ref{fig:f3_seven_source}(a)), the single treeon joins the three core quarks while each added pair remains a direct meson. In the `double-exchange' graph (Fig.~\ref{fig:f3_seven_source}(c)), the treeon instead joins the isolated red and green quarks to the blue core quark, and the remaining red and green connections swap partners.

To state the result as an energy comparison, let $L_0$ be the length of the cluster graph. Let $L_1$ be the shortest length among the six of the twenty possible single-treeon pairings that retain exactly one of the two original meson strings. Finally, let $L_2$ be the length of the double-exchange graph. With a string tension $\sigma>0$, the energy differences are

\begin{equation}
 \Delta V_i=\sigma\,(L_i-L_0),\qquad i=1,2 .
 \label{eq:cooperative_energy_difference}
\end{equation}

When $\Delta V_1>0$ and $\Delta V_2<0$, every exchange confined to one side costs energy relative to the original cluster, while exchanging on both sides lowers the energy. We call this sign pattern cooperative rearrangement.

The two graphs have closed forms. The cluster graph has $L_0=\sqrt3+2a$, independent of $D$. This length is the sum of the Y string of the unit core triangle, which has length $\sqrt3$, and the two meson strings, each of length $a$. For the double exchange, the isosceles triangle formed by the blue core quark $B_c$ and the added red and green quarks $R_m$ and $G_m$ has half-base $D$ and height $h=\sqrt{1/3+a^2/4}$. The two reconnected meson strings each have length $s=\sqrt{(D-1/2)^2+1/12+a^2/4}$. These two lengths give

\begin{equation}
 L_2=\begin{cases}
 2s+h+\sqrt3D, & D\leq\sqrt3\,h,\\
 2s+2\sqrt{D^2+h^2}, & D\geq\sqrt3\,h .
 \end{cases}
 \label{eq:seven_source_double_length}
\end{equation}

For $D<\sqrt3\,h$ the apex angle at $B_c$ is below $120^\circ$ and the minimizing treeon lies inside the triangle. The treeon reaches $B_c$ at $D=\sqrt3\,h$ and stays there for larger $D$. The two expressions agree at the boundary.

The grid of parameters $(a,D)$ identifies a change between these two graphs within the same single-treeon sector. The four fixed-color single-treeon graphs can also be evaluated in closed form, because the treeon is the geometric median of its three incident quarks. The cluster and double-exchange graphs cross at $D=0.710561799$ with $L=2.732050808$ for $a=0.50$. For $a=0.20$, $0.35$, $0.75$, and $1.00$ the corresponding crossings are $D=0.537262554$, $0.635714121$, $0.813237819$, and $0.901632186$. The red-exchange and green-exchange graphs are degenerate with each other by the reflection $x\to -x$ together with $R\leftrightarrow G$, and at every crossing with either the cluster or the double-exchange graph, the red-exchange and green-exchange lengths exceed the smaller of the cluster and double-exchange lengths at the same $D$. This degeneracy is why we retain the final matchings as well as the treeon and anti-treeon counts. On the grid of all $5\times361=1805$ parameter pairs $(a,D)$ with $D=0.3000,0.3025,\ldots,1.2000$ (361 equally spaced values with step $0.0025$) and $a\in\{0.20,0.35,0.50,0.75,1.00\}$ (five values), the closed forms of the four fixed-color graphs agree with direct numerical evaluation to $5.0\times10^{-13}$ when lengths are measured in units of the side length of the core triangle, and near the $a=0.50$ crossing the double-exchange graph is the shorter one on the small-$D$ side and the cluster graph on the large-$D$ side.

Appendix~\ref{app:twenty_pairings} gives the winner map and the gap to the next pairing at each of the five located crossings.

At $(a,D)=(0.50,0.69)$, the Y-string lengths are $1.732051$ for the original cluster, $1.819846$ for the best single-side exchange, and $1.824268$ for the double exchange. Reconnecting one side saves $0.073464$ on the meson string at a cost of $0.087795$ on the Y string, giving $\Delta V_1/\sigma=+0.014332$. Reconnecting both sides saves $0.146927$ on the two meson strings at a Y-string cost of $0.092217$, giving $\Delta V_2/\sigma=-0.054710$. At $(a,D)=(0.20,0.525)$, the best single-side exchange again costs energy ($\Delta V_1/\sigma=+0.011716$). At $(a,D)=(0.20,0.525)$, the double exchange lengthens the meson strings by $0.213052$ in total and shortens the Y string by $0.236778$, giving $\Delta V_2/\sigma=-0.023725$. Fig.~\ref{fig:f3_seven_source}(f) compares these contributions.

The interval in which the two signs differ is bounded by two roots. At $D_1$, the best single-side exchange becomes as long as the cluster graph. At $D_2$, the double exchange becomes as long as the cluster graph. Table~\ref{tab:cooperative_windows} lists the five intervals obtained for the five values of $a$ of Fig.~\ref{fig:f3_seven_source}. Inside each interval the double exchange is the shortest of the twenty pairings and the best single-side exchange is longer than the cluster graph.

\begin{table}[!htbp]
\centering
\caption{Cooperative intervals for five meson sizes. At $D_1$ the best single-side exchange is degenerate with the cluster. At $D_2$ the double exchange is degenerate with the cluster. Evaluating the equal-length equations at the unrounded roots gives maximum absolute residual below $10^{-15}$ when lengths are measured in units of the side length of the core triangle. The displayed roots are rounded to six decimal places.}
\label{tab:cooperative_windows}
\footnotesize
\begin{tabular}{@{}rrrr@{}}
\toprule
$a$ & $D_1$ & $D_2$ & $D_2-D_1$ \\
\midrule
$0.20$ & $0.513155$ & $0.537263$ & $0.024108$ \\
$0.35$ & $0.608678$ & $0.635714$ & $0.027036$ \\
$0.50$ & $0.679367$ & $0.710562$ & $0.031195$ \\
$0.75$ & $0.774283$ & $0.813238$ & $0.038954$ \\
$1.00$ & $0.854389$ & $0.901632$ & $0.047243$ \\
\bottomrule
\end{tabular}
\end{table}

All five intervals lie above $D=1/2$. For $1/2<D'<D$, clamp every vertex, including the free treeon, into the slab $|x|\leq D'$. This leaves the core fixed, moves the meson quarks and anti-quarks to their positions at $D'$ and weakly shortens every segment. Each pairing therefore has a non-decreasing minimum length as $D$ grows. Each single-side pairing contains a direct core-to-anti-quark segment of strictly increasing length. The double exchange contains two such segments. Strict increase of the single-side segment gives $L_1>L_0$ above $D_1$ in this range, and strict increase of the two double-exchange segments gives $L_2<L_0$ below $D_2$. At each of the five values of $D_1$, evaluation of the other nineteen pairings gives a minimum equal to $L_0$ to rounding precision. Their monotonicity then places the double exchange below every competitor throughout the open interval.

At each of the seven geometries checked with fixed RGB labels, the best upper bounds in the three higher sectors agree with the single-treeon value to rounding precision. Table~\ref{tab:f4_high_sector} gives the numerical interval widths that limit any further shortening at those points.

We analyze the static string energy of a symmetric source geometry in the single-treeon length model. In this model, a cooperative exchange means that both sides exchange within one and the same static pairing. The comparison concerns static configuration energies at a fixed source geometry.

\section{\texorpdfstring{Other applications}{Other applications}}\label{sec:applications}

We use the twisted tetraquark, the three-quark--three-anti-quark crossover, and the dibaryon geometry to examine changes in connectivity and in the treeon and anti-treeon counts within the length model of Section~\ref{sec:problem}. Within this length model, a crossover denotes an exchange in the ordering of two geometric string energies.

We begin with the twisted tetraquark, then increase the number of external quarks and anti-quarks and of treeons and anti-treeons through the three-quark--three-anti-quark and dibaryon examples.

\subsection{Twisted tetraquark}\label{subsec:twisted_tetraquark}

\begin{figure*}[!t]
\centering
\includegraphics[width=.95\linewidth]{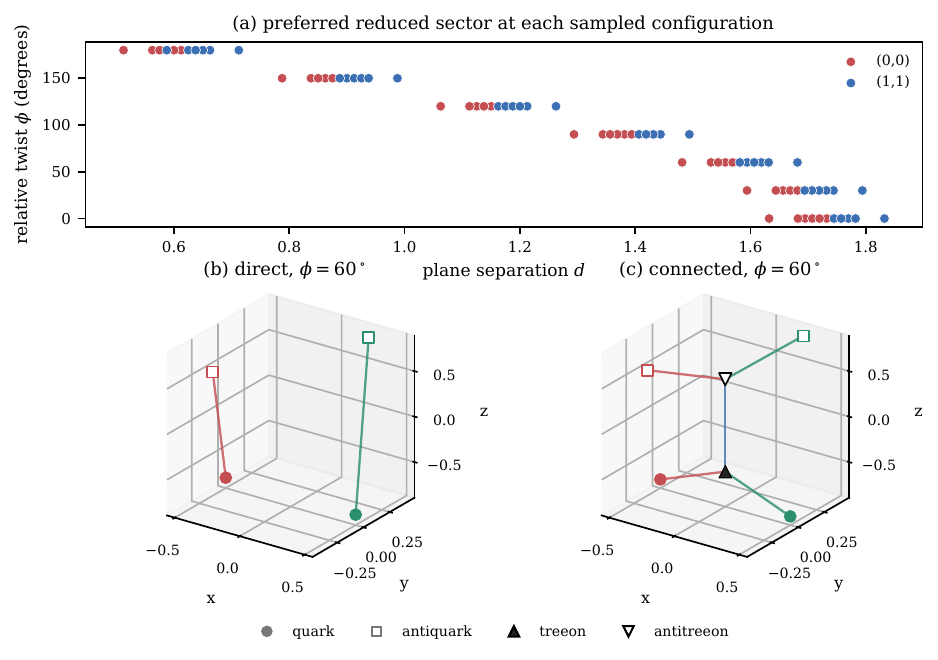}
\caption{Twisted tetraquark.  The top panel plots each sampled configuration of external quarks and anti-quarks as a point. Red and blue show the preferred reduced sectors $(0,0)$ and $(1,1)$ obtained by numerical selection and reduction at each sampled configuration of external quarks and anti-quarks.  The bottom panels show (a) direct and (b) connected configurations at $\phi=60^\circ$ on opposite sides of the crossover.  The $x$, $y$, and $z$ axes and grid show the three-dimensional orientation.}
\label{fig:twisted_tetraquark}
\end{figure*}

We now consider a twisted tetraquark. Two quarks lie in one plane and their two anti-quarks lie in a parallel plane, with the anti-quark pair rotated by an angle $\phi$ about the normal to the planes. We compare the two direct quark--anti-quark strings with connected networks containing a treeon--anti-treeon pair as the plane separation $d$ and the twist $\phi$ vary. Fig.~\ref{fig:twisted_tetraquark} summarizes the problem and the result. Its top panel shows the preferred reduced sector at each sampled configuration, and its lower panels illustrate the direct and connected geometries. Choose $s_R=-1$ and $s_G=1$. For $c=R,G$, the coordinates of the external quarks and anti-quarks are

\begin{align}
 \mathbf q_c&=(s_ca/2,0,-d/2),
 \label{eq:twisted_quark_coordinates}\\
 \bar{\mathbf q}_c&=(s_ca\cos\phi/2,s_ca\sin\phi/2,d/2).
 \label{eq:twisted_antiquark_coordinates}
\end{align}

Thus the anti-quark pair is rotated by $\phi$ relative to the quark pair. With $a=1$, the exact length of the two direct quark--anti-quark segments is

\begin{equation}
 L_{(0,0)}(d,\phi)=2\sqrt{d^2+a^2\sin^2(\phi/2)}.
 \label{eq:twisted_analytic}
\end{equation}

The tested count sectors are $(0,0)$, $(1,1)$, and $(2,2)$. We sample seven twist angles $\phi=0^\circ$, $30^\circ$, $60^\circ$, $90^\circ$, $120^\circ$, $150^\circ$, and $180^\circ$. For each angle we evaluate eleven separations $d=d_0+\Delta$ with $\Delta=-0.10$, $-0.05$, $-0.0375$, $-0.025$, $-0.0125$, $0$, $0.0125$, $0.025$, $0.0375$, $0.05$, or $0.10$. The centers $d_0$ for the seven angles, in the same order, are $\sqrt3$, $1.69375$, $1.58125$, $1.39375$, $1.16250$, $0.88750$, and $0.61250$. These $7\times11=77$ sampled points compare a direct arrangement with reduced sector $(0,0)$ and a nondegenerate connected arrangement with reduced sector $(1,1)$. Their branch lengths can exchange order even though the count sector minima obey the nesting inequality in Section~\ref{subsec:network}. At $\phi=0$, the crossover occurs at the analytic value $d_c=\sqrt3$. At the sampled points, final refinement using exact assignments yields sector $(2,2)$ configurations with two treeons and two anti-treeons. These $(2,2)$ configurations contain coincident treeon--anti-treeon pairs and therefore reproduce a lower-count graph.

This result generalizes the rectangle comparison to separation $d$ and rotation $\phi$. Across the sampled grid, independent groups of starts select the same preferred reduced sector at each geometry.

\subsection{Three-quark--three-anti-quark crossover}\label{subsec:six_source}

\begin{figure*}[!t]
\centering
\includegraphics[width=.95\linewidth]{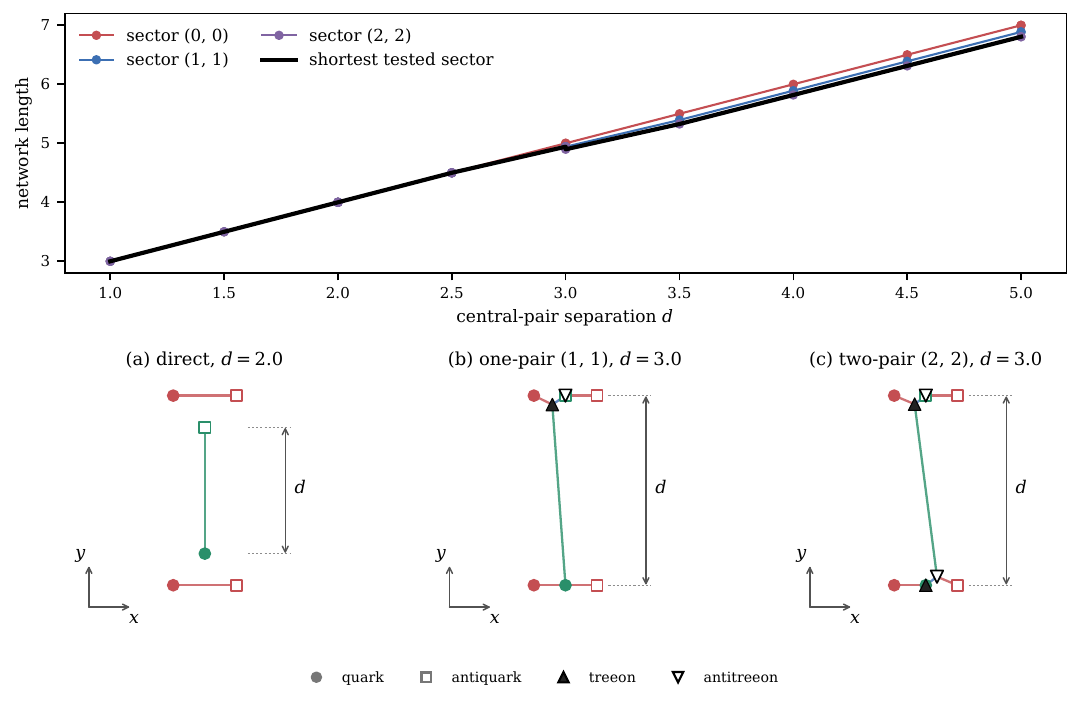}
\caption{Three-quark--three-anti-quark comparison.  The top panel shows each colored curve, which gives the numerical length in one count sector. The black curve is the shortest tested value at each $d$.  At $d=3$ and $d=5$ the $(2,2)$ curve lies lowest, the $(1,1)$ curve next, and the $(0,0)$ curve highest.  The bottom panel shows exact direct, one-pair $(1,1)$, and two-pair $(2,2)$ configurations in the plane $z=0$, drawn at the same scale. Arrows indicate the $x$ and $y$ directions. Each dimension line marks the vertical separation $d$ between the green quark and anti-quark. Coordinates, separations, and network lengths use a common arbitrary length unit. Marker meanings are the same as in Fig.~\ref{fig:rectangle_application}.}
\label{fig:six_application}
\end{figure*}

We next consider a planar system of three quarks and three anti-quarks, with four red-sector sources held fixed while the separation $d$ of the green quark--anti-quark pair is varied. We ask whether adding one or two treeon--anti-treeon pairs lowers the network length relative to direct quark--anti-quark strings. Fig.~\ref{fig:six_application} gives an overview. Its top panel compares the optimized lengths in the tested count sectors as functions of $d$, and its lower panels show the direct, one-pair, and two-pair configurations. The two red quarks are at $(-0.5,1.5,0)$ and $(-0.5,-1.5,0)$, and the two anti-red anti-quarks are at $(0.5,1.5,0)$ and $(0.5,-1.5,0)$, as shown by the filled and open markers in Fig.~\ref{fig:six_application}. A green quark lies at $(0,-d/2,0)$ and a green anti-quark at $(0,d/2,0)$. The scan uses the nine equally spaced separations $d=1.0,1.5,2.0,2.5,3.0,3.5,4.0,4.5,5.0$ (step $0.5$). The calculations compare sectors with zero, one, or two treeon--anti-treeon pairs. At the sampled separations $d\le2.5$, direct quark--anti-quark connections give the preferred reduced sector. At sampled $d\ge3$, the shortest configuration found is the sector $(2,2)$ network in which no treeon coincides with an anti-treeon. At $d=3$ its length is 4.898224, below the best $(1,1)$ length 4.942103. At $d=5$, the corresponding lengths are 6.805917 and 6.887296.

The additional treeon--anti-treeon pair lowers the best length found at these separations. Each plotted sector value is the shortest result found for that geometry. The search used one group of 20 at the nine scan geometries, three groups of 20 at the confirmation geometries $d=2$ and $d=2.5$, and five groups of 20 at the confirmation geometries $d=3$ and $d=5$. At $d=3$ the two-pair minimum $4.898224$ is reached by only one of the five groups. The other four yield the one-pair value $4.942103$. At $d=2.5$, the preferred reduced sector is $(0,0)$. All three quarks are joined directly to anti-quarks, with no treeon or anti-treeon. At $d=3$, the preferred reduced sector is $(2,2)$. The crossover therefore lies between $d=2.5$ and $d=3$.

\subsection{Dibaryon regrouping and \texorpdfstring{connected treeon networks}{connected treeon networks}}\label{subsec:dibaryon_twist}

\begin{figure*}[!t]
\centering
\includegraphics[width=.60\linewidth,height=.31\textheight,keepaspectratio]{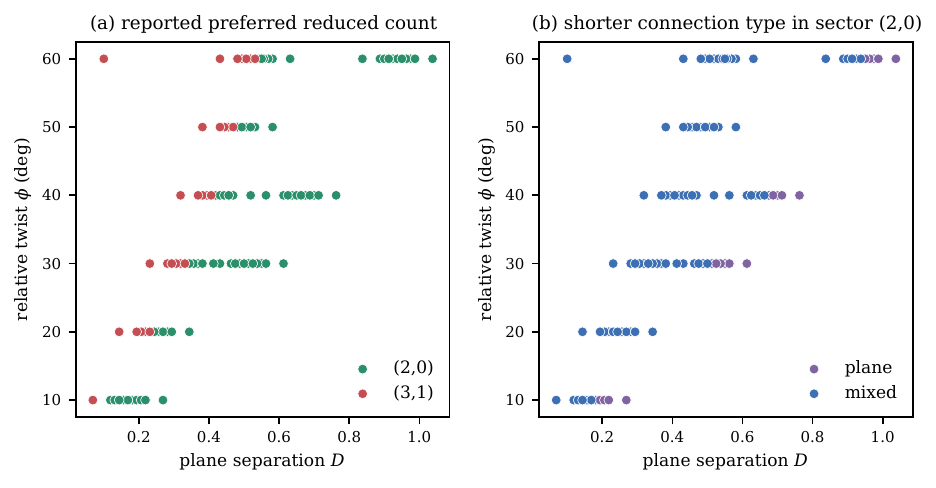}\\[0.4em]
\includegraphics[width=.80\textwidth,height=.40\textheight,keepaspectratio]{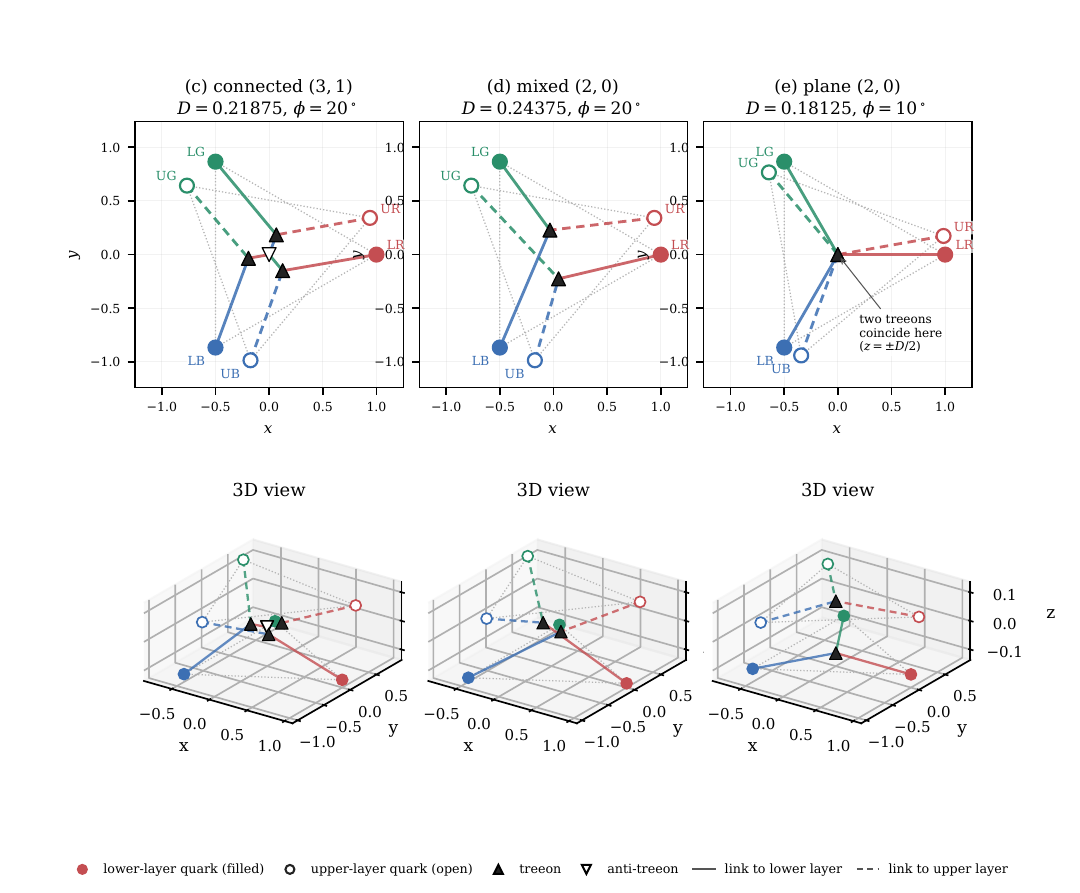}
\caption{Dibaryon comparison.  (a) Green and red points show the preferred reduced sectors $(2,0)$ and $(3,1)$, respectively, obtained by numerical classification of the reduced configuration at each geometry.  (b) Within sector $(2,0)$, purple points select the plane connection type and blue points select the mixed type. Points mark the calculated parameter values.  (c)--(e) The upper row shows top views projected onto the $xy$ plane of the connected, mixed, and plane configurations at $(D,\phi)=(0.21875,20^\circ)$, $(0.24375,20^\circ)$, and $(0.18125,10^\circ)$, respectively. The lower row shows the corresponding three-dimensional configurations. Filled and open circles mark quarks in the lower and upper layers, respectively. A link is solid when it terminates on a lower-layer quark or joins two internal nodes, and dashed when it terminates on an upper-layer quark. Thin grey dotted triangles are guides to the eye. In the top-view panel (e), the two treeons coincide in projection. Their vertical coordinates are $z=\pm D/2$. Coordinates and $D$ are expressed in units of the triangle radius $r=1$, and the twist $\phi$ in (a,b) is given in degrees. Within each row, the three configuration panels use the same scale and viewing direction. In the lower row the $z$ display axis is stretched relative to $x$ and $y$; its tick labels give the actual coordinates.}
\label{fig:dibaryon_twist}
\end{figure*}

We next ask how two color-singlet baryons arrange their strings when they are separated and rotated relative to each other. We model each baryon as an equilateral RGB quark triangle of radius $r=1$. The triangles lie in the parallel planes $z=-D/2$ and $z=D/2$, separated by $D$, and the upper triangle is twisted by $\phi$ about the $z$ axis relative to the lower one. We compare separate baryonic flux configurations with connected multi-treeon networks linking the two triangles. Fig.~\ref{fig:dibaryon_twist} summarizes the result. Panel (a) shows the preferred reduced sector in the $(D,\phi)$ plane. Panel (b) distinguishes plane and mixed connection types within sector $(2,0)$. Panels (c)--(e) show connected, mixed, and plane configurations. For $k=0,1,2$ labeling $R,G,B$, let $\theta_k=2\pi k/3$ as in Section~\ref{subsec:analytic_check}, and define

\begin{align}
 \mathbf q_{L,k}&=(r\cos\theta_k,r\sin\theta_k,-D/2),
 \label{eq:dibaryon_lower_coordinates}\\
 \mathbf q_{U,k}&=(r\cos(\theta_k+\phi),r\sin(\theta_k+\phi),D/2).
 \label{eq:dibaryon_upper_coordinates}
\end{align}

Here $L$ and $U$ denote the lower and upper planes. The planes are separated by $D$, and the upper triangle is rotated about the $z$ axis by $\phi$. All six external particles are quarks. We test the balanced sectors $(2,0)$, $(3,1)$, and $(4,2)$. We track two changes. The first is a change of preferred reduced sector between a connected $(3,1)$ network and a $(2,0)$ network. The second is a connection change within sector $(2,0)$. The `plane' type joins quarks within each plane. The `mixed' type joins quarks from both planes. To construct the sampled geometries, we form eleven-point windows $D=D_0+\Delta$ with $\Delta=-0.10$, $-0.05$, $-0.0375$, $-0.025$, $-0.0125$, $0$, $0.0125$, $0.025$, $0.0375$, $0.05$, or $0.10$. The centers used for the count change are $(D_0,\phi)=(0.24375,20^\circ)$, $(0.33125,30^\circ)$, $(0.41875,40^\circ)$, $(0.48125,50^\circ)$, and $(0.53125,60^\circ)$. The centers used for the connection type are $(D_0,\phi)=(0.16875,10^\circ)$, $(0.51250,30^\circ)$, $(0.66250,40^\circ)$, and $(0.93750,60^\circ)$. We also include the three points $(D,\phi)=(0.10,60^\circ)$, $(0.55,60^\circ)$, and $(0.95,60^\circ)$ and retain the distinct parameter pairs, leaving $101$ sampled geometries.

For each of the $101$ sampled geometries defined above, we classify the optimized matching graph after pair reduction. We group the three mixed orientations using a $120^\circ$ rotation and cyclic color relabeling, which leave all lengths unchanged. A connected $(3,1)$ graph is identified from its edges. Distinct treeon and anti-treeon positions are retained together with those edges. If a sector $(4,2)$ candidate contains a coincident opposite-type pair, step 6 of Algorithm~\ref{alg:combined} tests deletion and reruns HGAM in $(3,1)$. An accepted reduced result is then classified.

\section{Discussion and conclusions}\label{sec:conclusions}

The treeon optimization separates naturally into exact assignments at fixed treeon and anti-treeon positions and a continuous search over those positions. Our SHLS+HGAM method combines a short soft-matching initialization with geometric-median relaxation under exact matchings. All lengths and final graphs presented use exact pairings.

The paired benchmark quantifies the tradeoff associated with SHLS initialization. With ten starts, SHLS+HGAM improves the mean relative excess from $0.248\%$ to $0.197\%$ and increases the reference-hit rate from $70\%$ to $76\%$. It also requires $417.5\,\mathrm{s}$ instead of $384.6\,\mathrm{s}$, while pure HGAM has the smaller maximum excess in this sample. We therefore view SHLS as an initialization option whose value depends on the accuracy target and available computation time. For the instances and number of restarts considered here, it lowers the mean excess. An equal-time comparison and instance-level uncertainty estimates would be needed to assess the broader computational advantage of the soft-matching stage.

The applications distinguish changes in the treeon and anti-treeon counts from changes in connectivity at fixed count. The dibaryon geometry makes this distinction explicit, and the seven-source geometry of Section~\ref{sec:seven_source} adds a third case. At fixed count and fixed connectivity class, the two meson strings can be reconnected cooperatively. The rectangle comparison checks the computed lengths against the analytic branches, and the prescribed-coordinate baryon--anti-baryon calculation checks geometric length evaluation. The restart comparison measures the dependence on initialization. These checks address different parts of the computation.

An additive estimate for the two exchanges would predict a positive energy change throughout the cooperative interval, since each side separately costs energy. The two sides share one treeon whose optimal position depends on all three incident quarks. The double exchange can therefore gain energy through the two meson strings or through the Y string, as the two examples in Fig.~\ref{fig:f3_seven_source}(f) show. The comparison concerns the energies of static configurations.

The optimized geometries also suggest spatial paths for a lattice calculation. A gauge-invariant trial operator can transport the colors along each segment with a Wilson line and contract the three indices at a treeon or anti-treeon with $\epsilon_{abc}$ or $\epsilon^{abc}$. Before specifying paths, the twenty bare contractions of five quarks and two anti-quarks have rank $11$, the dimension of the singlet subspace of $3^5\otimes\bar3^{\,2}$.

The four fixed-color contractions span a four-dimensional subspace. Their bare Gram matrix has eigenvalues $96$, $48$, $48$, and $24$, and the normalized color inner product of the cluster and double-exchange tensors is $+1/9$. Once Wilson lines are attached, overlaps depend on the spatial paths and the gauge fields. Near the crossover, a $2\times2$ correlation matrix built from the cluster and double-exchange operators would give a first test of how their overlaps with low-lying static states vary with $D$.

\appendix

\section{Implementation details and full settings}\label{app:implementation}

\setcounter{algorithm}{0} \renewcommand{\thealgorithm}{A.\arabic{algorithm}} \renewcommand{\theHalgorithm}{appendix.\arabic{algorithm}} The routines and full parameter lists are collected here so that the main method can be read as one search workflow. They retain the assignment, scaling, and reference-search specifications used in the preceding sections.

\begin{figure*}[!t]
\includegraphics[width=.95\linewidth]{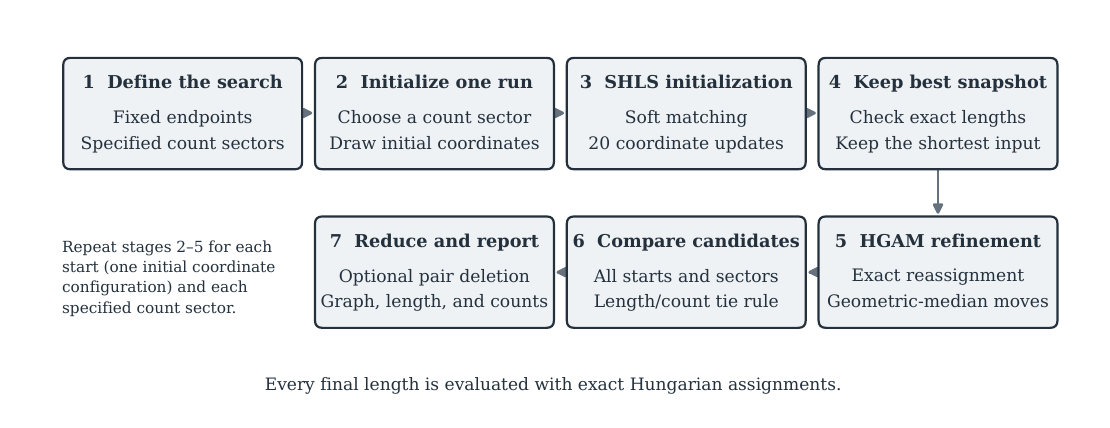}
\caption{Organization of the search. Stages 2--5 are repeated for each start, meaning each initial coordinate configuration drawn for the search, and for each count sector specified in the search settings. Stage 6 compares the resulting candidates. Stage 7 applies pair reduction only when several count sectors are specified and keeps the count sector distinct from the reduced sector. Pure HGAM omits the SHLS stage and starts directly from the initial coordinates.}
\label{fig:method_workflow}
\end{figure*}

Fig.~\ref{fig:method_workflow} summarizes the search workflow.

\subsection{Hungarian assignment routine}

Algorithm~\ref{alg:hungarian} states the assignment procedure. The array $p_j$ stores the row currently assigned to column $j$. Column 0 is a dummy column. The arrays $u_i$ and $v_j$ are auxiliary real-valued row and column adjustments maintained by this routine. They enter only through the differences $D^{(c)}_{ij}-u_i-v_j$ in step 4 and are unrelated to the coordinate vectors $\mathbf u_i$ and $\mathbf v_j$ of Section~\ref{subsec:fractional_matching}. An augmenting path is a sequence of alternating unassigned and assigned pairs that adds one new row to the matching. The array $\mathrm{way}_j$ stores the previous column on this path and $\mathrm{used}_j$ marks columns already reached. During one augmentation, $j_0$ is the current column, $i_0$ the current row, $j_1$ the next column, $\delta$ the smallest available correction, and $\mathrm{min}_j$ the best current correction for column $j$. At termination, the array $p_j$ holds the complete assignment, and $\pi_c(i)=j$ exactly when $p_j=i$. Applying Algorithm~\ref{alg:hungarian} to the red, green, and blue matrices gives Eq.~\eqref{eq:hard_objective}.

\begin{fixedalgorithm}
\refstepcounter{algorithm}\label{alg:hungarian}
\noindent\textbf{Algorithm \thealgorithm. Hungarian minimum-cost assignment.}  Input: a square distance matrix $D^{(c)}\in\RR^{n_c\times n_c}$, where $n_c$ is the number of items in one start or end list.  Output: the permutation $\pi_c$, with $\pi_c(i)=j$ exactly when row $i$ is paired with column $j$, and its length $\ell_H=\sum_i D^{(c)}_{i,\pi_c(i)}$.  Index 0 is used only as the dummy column.\par\smallskip
\footnotesize
\begin{tabular}{@{}r p{0.88\linewidth}@{}}
\toprule
1 & Set $u_i=0$ for $i=0,\ldots,n_c$, $v_j=0$, $p_j=0$, and $\mathrm{way}_j=0$ for $j=0,\ldots,n_c$.\\
2 & \textbf{for} each row $i=1,\ldots,n_c$: set $p_0=i$, $j_0=0$, $\mathrm{used}_j=\mathrm{false}$, and $\mathrm{min}_j=+\infty$ for $j=1,\ldots,n_c$.\\
3 & \quad \textbf{repeat}: mark $\mathrm{used}_{j_0}=\mathrm{true}$, set $i_0=p_{j_0}$, $\delta=+\infty$, and $j_1=0$.\\
4 & \quad \quad \textbf{for} every $j=1,\ldots,n_c$ with $\mathrm{used}_j=\mathrm{false}$: set $q=D^{(c)}_{i_0j}-u_{i_0}-v_j$.  If $q<\mathrm{min}_j$, set $\mathrm{min}_j=q$ and $\mathrm{way}_j=j_0$.  If $\mathrm{min}_j<\delta$, set $\delta=\mathrm{min}_j$ and $j_1=j$.\\
5 & \quad \quad For $j=0,\ldots,n_c$, add $\delta$ to $u_{p_j}$ and subtract $\delta$ from $v_j$ when $\mathrm{used}_j=\mathrm{true}$. Otherwise subtract $\delta$ from $\mathrm{min}_j$ for $j>0$.  Set $j_0=j_1$.\\
6 & \quad \textbf{until} $p_{j_0}=0$.  The unmatched column $j_0$ has been reached.\\
7 & \quad \textbf{repeat}: set $j_1=\mathrm{way}_{j_0}$, set $p_{j_0}=p_{j_1}$, and set $j_0=j_1$. Repeat \textbf{until} $j_0=0$.\\
8 & Set $\pi_c(p_j)=j$ for every $j=1,\ldots,n_c$, and return $\pi_c$ and $\ell_H$.\\
\bottomrule
\end{tabular}
\end{fixedalgorithm}

\subsection{Log-Sinkhorn scaling routine}

Section~\ref{subsec:fractional_matching} defines the entropy-regularized objective and coordinate derivatives in Eqs.~\eqref{eq:soft_channel_value}, \eqref{eq:soft_total_value}, and~\eqref{eq:soft_row_gradient}--\eqref{eq:soft_column_gradient}. This routine supplies the finite-iteration approximations to the weights used in those derivatives. Logarithmic scaling limits numerical underflow, but at the iteration limit $K_{\rm SK}$ the residual in Eq.~\eqref{eq:marginal_residual} may still exceed $\tau_{\rm SK}$.

In each color channel the potentials $f$ and $g$ start at zero and carry over between SHLS steps. Their initial values can affect $\widetilde P$ after finitely many iterations but leave the minimizer of Eq.~\eqref{eq:soft_assignment} unchanged.

\begin{fixedalgorithm}
\refstepcounter{algorithm}\label{alg:log_sinkhorn}
\noindent\textbf{Algorithm \thealgorithm. Log-Sinkhorn for one color channel.}  Input: $\widehat{D}^{(c)}\in\RR^{n_c\times n_c}$, $\varepsilon>0$, tolerance $\tau_{\rm SK}$, iteration limit $K_{\rm SK}$, and optional previous row and column potentials $f,g\in\RR^{n_c}$.  Output: the approximate weights $P=\widetilde P$ and updated $f,g$.  For numerical stability, the log-sum $\log\sum_{j=1}^{n_c} e^{z_j}$ is evaluated after subtracting the largest $z_j$; this subtraction avoids overflow without changing the result.\par\smallskip
\footnotesize
\begin{tabular}{@{}r p{0.88\linewidth}@{}}
\toprule
1 & If no previous potentials are supplied, set $f_i=g_j=0$ for $i,j=1,\ldots,n_c$.\\
2 & \textbf{For} $s=1,\ldots,K_{\rm SK}$, set $f_i=-\varepsilon\log\sum_{j=1}^{n_c}\exp[(g_j-\widehat{D}^{(c)}_{ij})/\varepsilon]$ for every row, then set $g_j=-\varepsilon\log\sum_{i=1}^{n_c}\exp[(f_i-\widehat{D}^{(c)}_{ij})/\varepsilon]$ for every column.\\
3 & Every five iterations and at $s=K_{\rm SK}$, set $P_{ij}=\exp[(f_i+g_j-\widehat{D}^{(c)}_{ij})/\varepsilon]$. Stop if $e_{\rm marg}\le\tau_{\rm SK}$.\\
4 & Return $P,f,g$.\\
\bottomrule
\end{tabular}
\end{fixedalgorithm}

\subsection{Full SHLS+HGAM controls}

\begin{table*}[!t]
\centering
\caption{SHLS+HGAM settings. The table lists the numerical control parameters used in Algorithms~\ref{alg:log_sinkhorn}, \ref{alg:hgam}, and~\ref{alg:combined}.  The initialization box and the number of starts are specified for each calculation.}
\label{tab:shls_hyperparameters}
\footnotesize
\begin{tabular}{@{}p{3.2cm}p{2.7cm}p{2.2cm}p{7.0cm}@{}}
\toprule
Quantity & Symbol & Default & Role \\
\midrule
Independent starts & --- & $1$ or $10$ ($20$ in applications) & Independent initial treeon and anti-treeon configurations, with the shortest completed result retained. \\
Soft updates & $K_S$ & $20$ & Number of analytic SHLS coordinate updates before HGAM. \\
Regularization endpoints & $\varepsilon_0,\varepsilon_f$ & $0.5,0.05$ & Endpoints of the geometric schedule in Eq.~\eqref{eq:shls_temperature}. \\
Step-size endpoints & $\eta_0,\eta_f$ & $0.10,0.02$ & Endpoints of the cosine schedule in Eq.~\eqref{eq:shls_schedules}. \\
Adam parameters & $\beta_1,\beta_2,\epsilon_A$ & $0.9,0.999,10^{-8}$ & Weights for the two running averages and the zero-division safeguard. \\
Slope bound & $g_{\max}$ & $1$ & Componentwise limit on the SHLS search direction. \\
Distance regularizer & $\rho_d$ & $10^{-12}$ & Keeps Eq.~\eqref{eq:regularized_distance} and its slope finite at coincident points. \\
Sinkhorn stopping & $\tau_{\rm SK},K_{\rm SK}$ & $10^{-6},25$ & Marginal-error tolerance and maximum scaling iterations per color and SHLS update. \\
Exact-check interval & $q_E$ & $5$ & Frequency of exact Hungarian evaluations during SHLS. \\
HGAM alternating-sweep limits & $K_H,K_H^{\min}$ & $200,1$ & Maximum and minimum numbers of alternating sweeps. \\
HGAM length test & $\tau_L^{\rm abs},\tau_L^{\rm rel}$ & $10^{-9},10^{-12}$ & Absolute and relative parts of the alternating-sweep stopping test. \\
HGAM position test & $\tau_X$ & $10^{-6}$ & Maximum treeon or anti-treeon displacement allowed at convergence. \\
Alternating sweeps with stable matchings & $q_\pi$ & $2$ & Required number of consecutive alternating sweeps with unchanged exact matchings. \\
Geometric median & $\tau_{\rm GM},K_{\rm GM}$ & $10^{-10},200$ & Displacement tolerance in Eq.~\eqref{eq:weiszfeld}, criterion for coincident neighbor positions, and iteration limit. \\
Monotonic allowance & $\tau_m$ & $10^{-12}$ & Numerical allowance when deciding whether an HGAM node move is non-increasing. \\
Pair-split test & $r_c,r_s,\tau_s$ & $\begin{array}{c}10^{-7},0.05,\\10^{-12}\end{array}$ & Coincidence distance, trial split distance, and required length decrease, all except $\tau_s$ scaled by $\ell_0$. \\
Final deduplication & $r_d,\tau_d^{\rm abs},\tau_d^{\rm rel}$ & $\begin{array}{c}10^{-7},10^{-8},\\10^{-12}\end{array}$ & Distance threshold and length allowances for removing an opposite-type pair in results with several count sectors. \\
Tie tolerance & $\tau_{\rm tie}$ & $10^{-3}$ & Prefer fewer treeons and anti-treeons when two final lengths are numerically tied. \\
\bottomrule
\end{tabular}
\end{table*}

The concise controls in Table~\ref{tab:core_settings} summarize the main search settings. The following table also lists the stopping tests and the treatment of coincident points and opposite-type pairs.

\subsection{\aoref{} reference implementation}\label{app:ao_reference}

\begin{table*}[!t]
\centering
\caption{\aoref{} settings. Each of the $B_{\rm AO}=100$ Adam trajectories ends with HGAM using Table~\ref{tab:shls_hyperparameters}. The reference is the shortest refined length.  The step-size schedule is $\eta_k=\eta_f+(\eta_0-\eta_f)[1+\cos(\pi\min(k/1000,1))]/2$.}
\label{tab:ao_hyperparameters}
\footnotesize
\begin{tabular}{@{}p{3.2cm}p{2.7cm}p{2.2cm}p{7.0cm}@{}}
\toprule
Quantity & Symbol & Default & Role \\
\midrule
Random starts & $B_{\rm AO}$ & $100$ & Independent uniformly initialized trajectories used to construct the benchmark reference. \\
Maximum updates & $K_{\rm AO}$ & $1000$ & Upper bound on exact-length updates in one trajectory. \\
Finite-difference increment & $h$ & $10^{-5}$ & Forward coordinate perturbation in Eq.~\eqref{eq:hard_gradient}. \\
Step-size endpoints & $\eta_0,\eta_f$ & $0.20,0.02$ & Initial and final values of the cosine-decay move size. \\
Adam parameters & $\beta_1,\beta_2,\epsilon_A$ & $0.9,0.999,10^{-8}$ & Weights for the two running averages and the zero-division safeguard. \\
Slope bound & $g_{\max}$ & $1$ & Limits each finite-difference slope before the Adam update. \\
Stopping tolerance & $\tau_{\rm AO}$ & $10^{-6}$ & Stop when two successive exact lengths differ by less than this value. \\
Padding width & $p_{\rm box}$ & $0.5$ & Temporary allowance outside the initial box before the final exact evaluation. \\
Tie tolerance & $\tau_{\rm tie}$ & $10^{-3}$ & Prefer fewer treeons and anti-treeons when two final lengths are numerically tied. \\
\bottomrule
\end{tabular}
\end{table*}

For each fixed count sector, $B_{\rm AO}$ is the number of independent starts, $K_{\rm AO}$ is the maximum update count, and the initial coordinates are drawn uniformly from the coordinate box. The coordinate slopes and Adam updates are defined in Eqs.~\eqref{eq:hard_gradient} and~\eqref{eq:adam_first_moment}--\eqref{eq:adam_update}.

\begin{fixedalgorithm}
\refstepcounter{algorithm}\label{alg:ao_reference}
\noindent\textbf{Algorithm \thealgorithm. \aoref{} for a fixed count sector.}  $H(\mathbf X)$ is the sum of the three exact color-channel lengths obtained with Algorithm~\ref{alg:hungarian}, $\operatorname{clip}(\mathbf g,-g_{\max},g_{\max})$ limits each component of the finite-difference slope, and the padded box is the coordinate box enlarged by $p_{\rm box}$ in every coordinate direction.  The output is the refined configuration with the shortest exact length among $B_{\rm AO}$ starts.\par\smallskip
\footnotesize
\begin{tabular}{@{}r p{0.88\linewidth}@{}}
\toprule
1 & Set the best length $L_*=+\infty$.  \textbf{For} restart $r=1,\ldots,B_{\rm AO}$, draw $\mathbf X_0$ uniformly in the coordinate box and set the Adam moments $\mathbf m_0=\mathbf v_0=\mathbf0$.\\
2 & \quad \textbf{For} update $k=0,\ldots,K_{\rm AO}-1$, evaluate $L_k=H(\mathbf X_k)$ and the finite-difference slope vector $\mathbf g_k$ from Eq.~\eqref{eq:hard_gradient}.\\
3 & \quad Set $\mathbf g_k\leftarrow\operatorname{clip}(\mathbf g_k,-g_{\max},g_{\max})$, compute $\eta_k$ from the cosine schedule in Table~\ref{tab:ao_hyperparameters}, and apply Eqs.~\eqref{eq:adam_first_moment}--\eqref{eq:adam_update} to obtain $\mathbf X_{k+1}$.  If a coordinate lies outside the padded box, move it to the nearest boundary of the padded box.\\
4 & \quad If $k>0$ and $|L_k-L_{k-1}|<\tau_{\rm AO}$, end the Adam updates for this restart.\\
5 & \quad Run HGAM (Algorithm~\ref{alg:hgam}) from the final Adam coordinates. If the refined length is below $L_*$, store that length, its coordinates, and the exact matchings.\\
6 & Return the stored configuration after all $B_{\rm AO}$ restarts.\\
\bottomrule
\end{tabular}
\end{fixedalgorithm}

\section{\texorpdfstring{Higher-count sectors of the seven-source geometry}{Higher-count sectors of the seven-source geometry}}\label{app:high_sector}

At the seven geometries in Table~\ref{tab:f4_high_sector} we enumerated fixed-RGB graphs in sectors $(k,k-1)$ with $k=1,2,3,4$, namely $(1,0)$ through $(4,3)$. With all labels fixed, the three color channels are independent perfect matchings. In sector $(k,k-1)$ the red and green channels each contain $k+1$ sources and sinks, whereas the blue channel contains $k$. Hence the number of labeled graphs is $(k+1)!^{\,2}k!$, giving $4$, $72$, $3456$, and $345600$ for $k=1,\ldots,4$. Internal nodes are not physically labeled, so we next quotient by $S_k\times S_{k-1}$, which permutes the treeons and anti-treeons separately while preserving the color of every edge. The group orders are $k!(k-1)!=1,2,12,144$. Applying Burnside's lemma gives $4$, $36$, $296$, and $2484$ color-preserving classes. The excess over the free-orbit values $4$, $36$, $288$, and $2400$ comes from colored graphs with nontrivial relabeling symmetries. The total length does not depend on which color channel carries a segment, so we finally group classes having the same uncolored edge multiset up to internal relabeling. This leaves $4$, $36$, $264$, and $1934$ distinct length objectives. For each objective we used a feasible geometry and a floating-point dual repair to estimate a length interval. At each geometry the best upper bounds found in all four sectors agree to rounding precision. In each higher sector, the configuration with the smallest length found reduces to $(1,0)$ upon deletion of coincident treeon--anti-treeon pairs.

Across the seven points, the largest original interval widths are $4.44\times10^{-16}$, $1.02\times10^{-11}$, $1.69\times10^{-8}$, and $3.28\times10^{-5}$, respectively. A connected component containing only internal treeons and anti-treeons can collapse to a point at zero length, so the lower-sector lower bound also bounds the length objective of any graph with such a component. This tightens the largest $(4,3)$ width to $1.92\times10^{-9}$. Table~\ref{tab:f4_high_sector} gives the resulting floating-point brackets for each point and sector.

An independent search used 100 random starts per geometry and sector. Of these, $2640/2800$ reproduced the best known upper bound to within $10^{-9}$. The largest undershoot was $4.44\times10^{-16}$. All four groups with misses belonged to $(1,0)$. At $(a,D)=(0.20,0.537262554)$, 75 of 100 starts hit the bound. At $a=0.50$, the counts were 73, 51, and 41 at $D=0.65$, $0.710561799$, and $0.7125$, respectively. At the middle point the excess for the missed starts was $0.042681$, the gap to the next distinct pairing. All reduced graphs obtained in the search have one treeon, denoted $(1,0)$ here and $(0,1)$ in the earlier notation.

\begin{table}[!htbp]
\centering
\caption{Widths of the numerical intervals of the four fixed-color sectors at the seven rechecked geometries, after the contraction of source-free internal components. Entries at or below $10^{-14}$ are marked as rounding level. The table covers $7$ geometries and $4$ sectors. The independent random search of Appendix~\ref{app:high_sector} used $2800$ starts. The intervals are floating-point brackets obtained from the dual repair.}
\label{tab:f4_high_sector}
\footnotesize
\resizebox{\linewidth}{!}{\begin{tabular}{@{}llrrrr@{}}
\toprule
$D$ & $a$ & $(1,0)$ & $(2,1)$ & $(3,2)$ & $(4,3)$ \\
\midrule
$0.537262554$ & $0.20$ & \text{rounding level} & $1.0\times10^{-11}$ & $1.0\times10^{-11}$ & $1.0\times10^{-11}$ \\
$0.45$ & $0.50$ & \text{rounding level} & \text{rounding level} & $8.3\times10^{-13}$ & $8.3\times10^{-13}$ \\
$0.65$ & $0.50$ & \text{rounding level} & \text{rounding level} & \text{rounding level} & $1.2\times10^{-9}$ \\
$0.710561799$ & $0.50$ & \text{rounding level} & \text{rounding level} & $2.7\times10^{-13}$ & $1.3\times10^{-9}$ \\
$0.7125$ & $0.50$ & \text{rounding level} & \text{rounding level} & \text{rounding level} & $1.0\times10^{-11}$ \\
$0.80$ & $0.50$ & \text{rounding level} & \text{rounding level} & \text{rounding level} & $1.3\times10^{-9}$ \\
$1.00$ & $0.50$ & \text{rounding level} & \text{rounding level} & \text{rounding level} & $1.9\times10^{-9}$ \\
\bottomrule
\end{tabular}}
\end{table}

\section{\texorpdfstring{Twenty single-treeon pairings of the seven-source geometry}{Twenty single-treeon pairings of the seven-source geometry}}\label{app:twenty_pairings}

\begin{figure*}[!t]
\centering
\includegraphics[width=.95\linewidth]{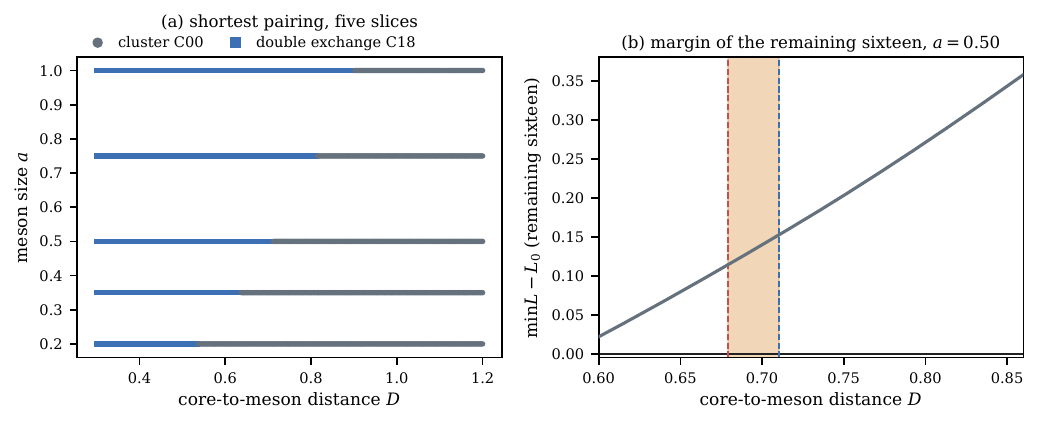}
\caption{Twenty single-treeon pairings of the seven-source geometry. (a) The shortest pairing at each point of the grid of parameters $(a,D)$ over five values of $a$. (b) At $a=0.50$, the smallest length among the sixteen pairings that are neither the cluster, the double exchange, nor the mirror single-side pair, relative to $L_0$. The shaded band is the cooperative interval of Fig.~\ref{fig:f3_seven_source}(d), the red dashed vertical line is $D_1$, and the blue dashed vertical line is $D_2$. Lengths are in units of the core side length.}
\label{fig:app_twenty_pairings}
\end{figure*}

The main text states that including all twenty possible single-treeon pairings does not lower the minimum length. Fig.~\ref{fig:app_twenty_pairings}(a) is the winner map of the grid of parameters $(a,D)$. Only the cluster pairing C00 and the double-exchange pairing C18 are ever the shortest, and the minimum over all twenty pairings equals the minimum over the four fixed-color graphs at every point of this grid of parameters $(a,D)$. Fig.~\ref{fig:app_twenty_pairings}(b) shows the smallest length among the sixteen pairings that are neither the cluster, the double exchange, nor the mirror single-side pair, relative to $L_0$. Table~\ref{tab:third_branch} lists, for the five slices of Fig.~\ref{fig:f3_seven_source}, the smallest gap between $L_0$ and the other eighteen pairings at $D_2$. That gap is always attained by the mirror pair of single-side exchanges.

\begin{table*}[!t]
\centering
\caption{The cooperative intervals of Table~\ref{tab:cooperative_windows} together with the smallest gap between $L_0$ and the eighteen single-treeon pairings other than the cluster and the double exchange, at $D_2$. The gap is attained by the mirror pair of single-side exchanges at every slice.}
\label{tab:third_branch}
\footnotesize
\begin{tabular}{@{}rrrrl@{}}
\toprule
$a$ & $D_1$ & $D_2$ & $D_2-D_1$ & \parbox[t]{4.0cm}{\raggedright smallest gap of the other eighteen at $D_2$} \\
\midrule
$0.20$ & $0.513155$ & $0.537263$ & $0.024108$ & $0.024338$ \\
$0.35$ & $0.608678$ & $0.635714$ & $0.027036$ & $0.034151$ \\
$0.50$ & $0.679367$ & $0.710562$ & $0.031195$ & $0.042681$ \\
$0.75$ & $0.774283$ & $0.813238$ & $0.038954$ & $0.055328$ \\
$1.00$ & $0.854389$ & $0.901632$ & $0.047243$ & $0.066961$ \\
\bottomrule
\end{tabular}
\end{table*}

\section*{Data availability statement}

Both the program and the data that support the findings of this study are openly available at \url{https://www.modelscope.cn/datasets/nbalexis/Treeon-Network_Optimization_for_Static_Multiquark_Systems_Benchmarks_and_Cooperative_Rearrangement}.

\section*{Use of generative AI}

We used Kimi k2.6 and Kimi k2.7 to generate the research code according to our specifications. Deepseek-v4.1-flash assisted us in drafting and polishing the manuscript. We have verified all results and take full responsibility for the content of this paper.

\begin{acknowledgements}
This work was supported in part by the National Natural Science Foundation of China under Grants No. 12575106, the Basic Research Projects of Universities in Liaoning Province (Grant No.~LJ212510165024).
\end{acknowledgements}

\renewcommand{\bibfont}{\footnotesize}
\bibliography{treeon}

\end{document}